\documentclass[aps,prx,10pt,twocolumn,amsmath,amssymb,groupedaddress,floatfix,
  nofootinbib]{revtex4-2}
\usepackage[T1]{fontenc}
\usepackage{lmodern,graphicx,booktabs,mathtools,xcolor}
\usepackage{microtype}
\usepackage{tikz,capt-of}
\usetikzlibrary{arrows.meta}
\definecolor{sea}{HTML}{006964}
\usepackage[colorlinks=true,linkcolor=sea,citecolor=sea,urlcolor=sea,
  pdfauthor={Stefano Pirandola},pdftitle={Exact quantum capacities of low-noise bosonic Gaussian channels}]{hyperref}
\newcommand{\hd}[1]{\par\smallskip\noindent\textit{#1}\enspace}
\newcommand{\thm}[1]{\par\smallskip\noindent\textbf{#1}\enspace}
\newcommand{\arx}[1]{\href{https://arxiv.org/abs/#1}{arXiv:#1}}
\newcounter{capcorollary}
\newcommand{\capcor}[2]{\par\smallskip\noindent
  \refstepcounter{capcorollary}\label{#2}%
  \textbf{Corollary \thecapcorollary\ (#1).}\enspace}
\newcounter{auxlemma}
\newcommand{\lemma}[2]{\par\smallskip\noindent
  \refstepcounter{auxlemma}\label{#2}\textbf{Lemma \theauxlemma\ (#1).}\enspace}
\allowdisplaybreaks[1]
\newcommand{\E}{\mathcal{E}}
\newcommand{\Ec}{\widetilde{\mathcal{E}}}
\newcommand{\C}{\mathbb C}\newcommand{\I}{\mathbb I}
\newcommand{\Tr}{\operatorname{Tr}}\newcommand{\id}{\operatorname{id}}
\newcommand{\Ic}{I_{\mathrm c}}\newcommand{\qf}{\widetilde Q_2}
\newcommand{\ket}[1]{\lvert #1\rangle}\newcommand{\bra}[1]{\langle #1\rvert}
\newcommand{\op}[1]{\ket{#1}\!\bra{#1}}

\newcommand{\ot}[1]{^{\otimes #1}}
\newcommand{\dd}{\mathrm d}
\newcommand{\HH}{\mathcal H}
\newcommand{\LL}{\mathcal L}

\newcommand{\NN}{\hat n}

\begin{document}
\title{Exact quantum capacities of low-noise bosonic Gaussian channels}
\author{Stefano Pirandola}
\affiliation{Department of Computer Science, University of York, York YO10 5GH, United Kingdom}
\begin{abstract}
For every positive photon budget, we determine the unassisted quantum
capacity of thermal attenuators, noisy amplifiers, and additive Gaussian
noise channels in explicit low-noise regions. Product thermal states
maximize coherent information at every block length. The same analysis yields
the three unconstrained capacities. For thermal loss, we identify regimes in which hashing is optimal for one-way distillation in both directions. The reverse rate can exceed the superadditive transmission rate at fixed total energy and, in the high-energy limit, provides a lower bound on the two-way quantum capacity shared by the attenuator and its reciprocal amplifier. These results
advance the characterization of bosonic quantum communication with
and without energy constraints.
\end{abstract}
\maketitle

\section{Introduction}\label{sec:intro}
Determining the quantum capacity of a noisy channel is a central
problem in quantum communication. In particular, for a bosonic channel $\E$,
a fundamental challenge is to determine its energy-constrained
quantum capacity $Q(\E,N)$ as a function of the mean photon
budget $N$ per channel use. Even if the channel is memoryless (the typical scenario), this
generally requires optimizing the coherent information per use
over arbitrarily long blocks \cite{Lloyd,Devetak,WQ}.
For pure loss and quantum-limited amplification, the thermal
input rate \cite{HW} attains the capacity whenever it is
positive \cite{WQ,WPG}. In the presence of excess noise,
however, a gap persists between this achievable rate and
upper bounds obtained by channel decomposition \cite{SWAT,NAJ},
even for additive Gaussian noise \cite{Lin}. Moreover, for some
thermal attenuators, correlated thermal inputs outperform
identical thermal inputs at the same mean energy \cite{NPJ}.

Here we determine the energy-constrained quantum capacity of
thermal attenuators, noisy amplifiers, and additive Gaussian
noise channels in explicit low-noise regions for every positive
photon budget. Our main result establishes the optimality of
product thermal states at every block length, allowing arbitrary
correlations and energy distributions across channel uses.
The key ingredient is a comparison of quantum relative
entropies \cite{NC,Simeone} between the outputs generated by
an arbitrary input and a thermal reference of the prescribed
mean energy. We show that this relative entropy is at least as
large at the receiver as in the full environment, including
the bath purifier. This yields a tight upper bound on coherent
information under a total energy constraint. The corresponding
unconstrained capacities follow as a direct corollary by taking
the high-energy limit and extending the result to the boundary
of the low-noise regions.

Knowing the exact capacity at finite energy also allows us to
quantify the benefits of additional communication resources.
We establish conditions under which hashing is optimal for
one-way entanglement distillation in both directions. For
thermal loss, the advantage of reverse distillation provides
a lower bound on the gain from two-way classical assistance.
We then investigate whether the unassisted capacity can be
increased by access to a second channel at fixed total energy.
Building on earlier studies of superactivation and activation
of Gaussian channels \cite{SSY,LTAL}, we show that a single
pure-loss channel of zero quantum capacity can provide a strict
gain and establish conditions under which this gain remains
smaller than that achieved by reverse distillation.

\section{Exact capacity at finite energy}\label{sec:capacity}

A memoryless, gauge-covariant Gaussian channel $\E=\E_{\tau,v}$
maps a thermal state $\theta_N$ of mean photon number $N$ to
$\theta_y$, with $y=\tau N+v$. Here $\tau>0$ is the power gain
and $v$ the vacuum output population \cite{Holevo}. We consider
\begin{subequations}\label{eq:families}
\begin{align}
 \LL_{\eta,\nu}&=\E_{\eta,(1-\eta)\nu}, &&0<\eta<1, \label{eq:loss-family}\\
 \mathcal A_{\kappa,\nu}&=\E_{\kappa,(\kappa-1)(\nu+1)}, &&\kappa>1, \label{eq:amplifier-family}\\
 \mathcal Z_\xi&=\E_{1,\xi}, &&\xi>0. \label{eq:additive-family}
\end{align}
\end{subequations}
The thermal-loss channel $\LL_{\eta,\nu}$ uses a beam splitter
of transmissivity $\eta$ and the noisy amplifier
$\mathcal A_{\kappa,\nu}$ a two-mode squeezer of gain $\kappa$.
Both couple the input to a thermal mode of mean photon number
$\nu$. The additive Gaussian noise channel $\mathcal Z_\xi$ adds
$\xi$ photons on average by circular Gaussian displacement. Note that we assume the condition
$v>\max(0,\tau-1)$ in this section.

\begin{figure*}[t!]
\centering
\includegraphics[width=0.9\textwidth]{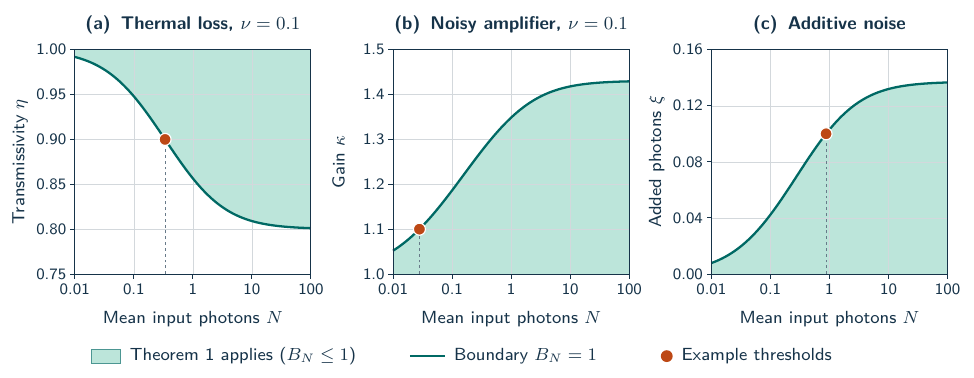}
\caption{Regions where Theorem~1 determines the unassisted quantum capacity.
The horizontal axis gives mean input photons per use on a logarithmic scale.
Shading marks $B_N\le1$, above the curve for (a) thermal loss and below
it for (b) noisy amplification and (c) additive noise. Panels (a) and (b)
use a bath population $\nu=0.1$. The dots mark the smallest budgets
$N_*$ that pass the test for (a) $\eta=0.9$, (b) $\kappa=1.1$, and
(c) $\xi=0.1$.}
\label{fig:regions}
\end{figure*}

Write $Q(\E,N)$ for the unassisted quantum capacity in
qubits per use under the constraint $T_\rho\le nN$, where
$N\ge0$, $T_\rho:=\Tr[\rho\sum_{j=1}^n\NN_j]$ is the total mean
photon number, and $\NN_j$ counts photons in mode $j$.
Write $Q(\E)$ for the unconstrained capacity and
$\Ic=S(B)-S(E)$ for coherent information, with $E$ the full
environment. Let $g(t)=(t+1)\log_2(t+1)-t\log_2 t$,
$g(0)=0$, and define
\begin{subequations}\label{eq:occup}
\begin{align}
 \Delta&=\sqrt{(N+y+1)^2-4\tau N(N+1)}, \label{eq:discriminant}\\
 u&=(\Delta-1+N-y)/2, \label{eq:occupation-u}\\
 w&=(\Delta-1-N+y)/2 . \label{eq:occupation-w}
\end{align}
\end{subequations}
The entropy of the complement on $\theta_N$ is $g(u)+g(w)$. Finally, put $\delta=1-\tau+v$, $A=2-\tau+3v$ and, for $N>0$,
$z_N=\sqrt v+\sqrt{\delta(1+1/N)}$. We establish the following.

\thm{Theorem 1 (finite energy).}
For $N>0$, define
\begin{equation}\label{eq:test}
 B_N(\tau,v):=\frac{z_N^2}{\tau^3}
 \left[A^2-(A-\tau)^2\frac{N}{N+1}\right]\le 1.
\end{equation}
Then $\theta_N^{\otimes n}$ maximizes coherent information over all
admissible inputs for every $n\ge1$, and
\begingroup\postdisplaypenalty=10000
\begin{equation}\label{eq:main}
 \boxed{Q(\E_{\tau,v},N)=J(N):=g(y)-g(u)-g(w).}
\end{equation}
\endgroup
Appendix~\ref{ap:overview} outlines the proof, which we give in
Appendices~\ref{ap:relative}--\ref{ap:condition}. The rate
in Eq.~\eqref{eq:main} is the forward hashing rate of
Ref.~\cite[Eq.~(29)]{SP}. For the converse, the difference between
the receiver and environment relative entropies bounds coherent
information by an affine function of the total input energy.
Its slope is nonnegative and the thermal product attains the bound.

\subsection{Capacity regions and energy thresholds}
For fixed channel parameters, $B_N$ decreases strictly with $N$.
It diverges at zero energy and tends to
\begin{equation}\label{eq:limit}
 B_\infty=\frac{(\sqrt{\delta}+\sqrt v)^2}{\tau^2}
                   [1+3(\delta+v)] .
\end{equation}
If $B_\infty<1$, there is a unique $N_*$ with $B_{N_*}=1$.
Theorem~1 applies at all $N\ge N_*$. If $B_\infty\ge1$, no
finite budget passes this test. Appendix~\ref{ap:condition} proves
these threshold properties and derives the curves in
Fig.~\ref{fig:regions}. The shaded regions expand as the photon
budget increases. In Appendix~\ref{ap:extension}, we also show that replacing
$A$ in Eq.~\eqref{eq:test} by $\tau+v+\tfrac{1+\sqrt{5}}{2}\delta$
enlarges all three regions of thermal optimality at every $N>0$.

\capcor{Bounds below the threshold}{cor:tangent}
If $B_\infty<1$, then for $0\le N\le N_*$,
\begin{equation}\label{eq:below}
 \boxed{\frac{N}{N_*}J(N_*)\le Q(\E,N)
 \le J(N_*)+J'(N_*)(N-N_*).}
\end{equation}
Both bounds are tight at $N=N_*$. Appendix~\ref{ap:energy}
proves the lower bound by time sharing and the upper bound
by taking the tangent to $J$ at $N_*$.

At sufficiently small positive $N$, the thermal input of
mean $N$ has negative coherent information and therefore
cannot be optimal (Appendix~\ref{ap:energy}). At $N=1/4$ for
$\LL_{0.9,0.1}$, the tangent bound reduces the gap to $J(N)$
by a factor of about six compared with the data-processing
bound \cite{SWAT}.

\section{Removing the energy constraint}\label{sec:infinite}
Let $\mathcal D_n$ be the set of $n$-mode input states.
Optimizing over all finite mean energies, define
\begingroup
\setlength{\abovedisplayskip}{4pt plus 1pt minus 1pt}
\setlength{\belowdisplayskip}{4pt plus 1pt minus 1pt}
\setlength{\abovedisplayshortskip}{1pt plus 1pt}
\setlength{\belowdisplayshortskip}{3pt plus 1pt minus 1pt}
\begin{equation}\label{eq:block}
 C_n(\E):=\frac{1}{n}
 \sup_{\substack{\rho\in\mathcal D_n\\ T_\rho<\infty}}
 \Ic(\rho,\E^{\otimes n}).
\end{equation}
For a bath of mean occupation $\nu\ge0$, put
\begin{equation}\label{eq:cthermal}
 c_\nu=(\sqrt{\nu+1}-\sqrt{\nu})^2 .
\end{equation}
We can then easily extend the previous finite-energy results to unconstrained quantum capacities.

\capcor{Unconstrained quantum capacities}{cor:unconstrained}
If $B_\infty\le1$, then for every $n\ge1$,
\begin{equation}\label{eq:unconstrained}
 Q(\E)=\lim_{N\to\infty}Q(\E,N)=C_n(\E)=\lim_{N\to\infty}J(N).
\end{equation}

\hd{(a) Thermal attenuation.}
For $x=\eta/(1-\eta)$ satisfying
\begin{equation}\label{eq:thermaltest}
 c_\nu x^2\ge x+6\nu+4,
\end{equation}
the capacity is
\begin{equation}\label{eq:thermalQ}
 Q(\LL_{\eta,\nu})=C_n(\LL_{\eta,\nu})=\log_2 x-g(\nu).
\end{equation}
The condition is $\eta\ge\eta_0$, where
\begin{equation}\label{eq:eta0}
 x_0=\frac{1+\sqrt{1+4c_\nu(6\nu+4)}}{2c_\nu},
 ~~ \eta_0=\frac{x_0}{1+x_0}.
\end{equation}

\hd{(b) Noisy amplification.}
Put $d=1-1/\kappa$. If $d+(6\nu+2)d^2\le c_\nu$, then
\begin{equation}\label{eq:ampQ}
 Q(\mathcal A_{\kappa,\nu})=C_n(\mathcal A_{\kappa,\nu})
       =-\log_2 d-g(\nu).
\end{equation}

\hd{(c) Additive Gaussian noise.}
For $0<\xi\le(\sqrt7-1)/12$,
\begin{equation}\label{eq:add}
 Q(\mathcal Z_\xi)=C_n(\mathcal Z_\xi)=-\log_2(e\,\xi).
\end{equation}
\par\endgroup

For positive excess noise and $B_\infty<1$, Theorem~1 holds
for all sufficiently large $N$. Appendix~\ref{ap:energy} proves
Corollary~\ref{cor:unconstrained} by taking this limit and treating
the threshold $B_\infty=1$ and the vacuum bath separately. For both thermal channels, Eqs.~\eqref{eq:thermalQ} and~\eqref{eq:ampQ}
show that the bath reduces the capacity at fixed gain or
transmissivity by exactly its entropy $g(\nu)$ in qubits per use.

\section{One-way entanglement distillation}\label{sec:conseq}
Alice can use the optimal thermal input of Theorem~1 to
distribute entanglement. She prepares a two-mode squeezed
vacuum $\ket{\psi_N}_{RA}$ that purifies $\theta_N$, keeps $R$,
and sends $A$ to Bob through $\E$. Each use gives one copy
of $\Omega_N=(\id_R\otimes\E)(\op{\psi_N})$ on $RB$. How many ebits per copy can they distill collectively?

Let $D_\to$ and $D_\leftarrow$ denote the optimal rates when
classical messages travel only from Alice to Bob or only from
Bob to Alice, respectively. Forward and reverse hashing
\cite{DW,RCI,PGPBL,PLOB} achieve the positive parts of
\begin{subequations}\label{eq:hashing}
\begin{align}
 J(N)&=S(B)-S(RB)=g(y)-g(u)-g(w), \label{eq:hashing-forward}\\
 J_{\rm rev}(N)&=S(R)-S(RB)=g(N)-g(u)-g(w). \label{eq:hashing-reverse}
\end{align}
\end{subequations}
In the forward direction, even a collective measurement by
Alice prepares an ensemble whose average input is thermal.
The affine converse therefore holds on average.

\capcor{Optimal hashing at finite energy}{cor:hash}
Under the assumptions of Theorem~1,
\begin{equation}\label{eq:oneway}
 D_\to(\Omega_N)=J(N)=Q(\E_{\tau,v},N).
\end{equation}
Exchanging $R$ and $B$ represents the same state as the
output of a probe sent through $\E_{\tau',v'}$ with
\begin{equation}\label{eq:reverse}
 N'=y,~~ \tau'=\frac{\tau N(N+1)}{y(y+1)},~~
 v'=\frac{N\delta}{y+1}.
\end{equation}
For a noisy channel, if $B_{N'}(\tau',v')\le1$, then
\begin{equation}\label{eq:otherway}
 D_\leftarrow(\Omega_N)=J_{\rm rev}(N)=Q(\E_{\tau',v'},N').
\end{equation}
For thermal loss with $N\ge\nu>0$, $B_N\le1$ already implies
the reverse condition. Appendix~\ref{ap:oneway} gives the proof.

\section{Two-way quantum communication}\label{sec:two}
With unlimited two-way classical communication, Alice and
Bob can distill in either direction and use the resulting
ebits for teleportation. Thus $Q_2(\E,N)$ is at least the
larger of the two rates. For $\E=\LL_{\eta,\nu}$ with
$B_N\le1$ and $N>\nu>0$, the joint entropy cancels, giving
\begin{equation}\label{eq:gap}
\begin{aligned}
 Q_2(\E,N)-Q(\E,N)
 &\ge D_\leftarrow(\Omega_N)-D_\to(\Omega_N)\\
 &=g(N)-g(y)>0 .
\end{aligned}
\end{equation}
Here $y=\eta N+(1-\eta)\nu<N$. The hashing rates
\cite[Eq.~(29)]{SP} thus give the exact one-way advantage and
a lower bound on the two-way gain (Appendix~\ref{ap:oneway}).

\hd{Two-way reciprocity.}
As $N\to\infty$, the exchanged channel in Eq.~\eqref{eq:reverse}
has $\tau'\to1/\eta$ and $v'\to(1/\eta-1)(\nu+1)$.
These are the parameters of the reciprocal amplifier.
With two-way assistance, the channels can simulate each
other asymptotically. Without an energy constraint, for
all $0<\eta<1$ and $\nu\ge0$,
\begin{equation}\label{eq:reciprocity}
 Q_2(\LL_{\eta,\nu})=Q_2(\mathcal A_{1/\eta,\nu}).
\end{equation}
Indeed, one use of either channel distributes a state for
reverse teleportation \cite{BK,LLSBP}. This simulates the
other channel in the opposite direction with uniformly
vanishing error as the resource energy grows \cite{PLB}.
Appendix~\ref{ap:oneway} proves the identity for adaptive protocols.

\capcor{Reverse distillation at high energy}{cor:reverse}
For $\E=\LL_{\eta,\nu}$, put $s=1-\eta$. If
$s+(6\nu+2)s^2\le c_\nu$, then
\begin{equation}\label{eq:revlimit}
\begin{aligned}
 \lim_{N\to\infty}D_\leftarrow(\Omega_N)
 &=Q(\mathcal A_{1/\eta,\nu})\\
 &=-\log_2 s-g(\nu)=:R_{\rm rev}.
\end{aligned}
\end{equation}
Equation~\eqref{eq:revlimit} identifies the optimal high-energy
reverse distillation rate with the unassisted quantum capacity
of the reciprocal amplifier. We first optimize over arbitrarily
many copies of $\Omega_N$ at fixed $N$, then let $N\to\infty$.
Appendix~\ref{ap:oneway} gives the proof. By Eq.~\eqref{eq:reciprocity},
$R_{\rm rev}$ is a lower bound on the common two-way capacity.
Under the stronger condition~\eqref{eq:thermaltest},
Corollary~\ref{cor:unconstrained}(a) gives
$R_{\rm rev}-Q(\LL_{\eta,\nu})=\log_2(1/\eta)$.

\section{Superadditivity at fixed energy}\label{sec:parallel}
Returning to fixed $N$, can we beat $J(N)$ without classical
communication? Pair $\E$ with a pure-loss channel $\LL_\lambda$
of transmissivity $0<\lambda\le1/2$. The two links now share
the same $N$ photons on average.

\capcor{Strict superadditivity}{cor:super}
For a noisy channel $\E$ satisfying Eq.~\eqref{eq:test},
the capacity per pair obeys
\begin{equation}\label{eq:super}
 0<Q(\E\otimes\LL_\lambda,N)-Q(\E,N)\le g(\lambda N).
\end{equation}
Since $Q(\LL_\lambda,N_2)=0$ for every $N_2$, the best separate
allocation puts all $N$ photons on $\E$ and attains $J(N)$. A separable input beats this
rate by correlating the photon number on $\E$ with a weak
coherent amplitude on the auxiliary mode. Appendix~\ref{ap:super}
proves both bounds.

For thermal loss under the conditions of Eq.~\eqref{eq:gap},
choose $\lambda$ such that $g(\lambda N)<g(N)-g(y)$. Then
\begin{equation}\label{eq:rate-order}
\begin{aligned}
 D_\to(\Omega_N)=Q(\E,N)&<Q(\E\otimes\LL_\lambda,N)\\
 &<D_\leftarrow(\Omega_N)\le Q_2(\E,N).
\end{aligned}
\end{equation}
All rates refer to one use of the noisy link. Even if all
$N$ photons went to the auxiliary mode, its output entropy
could not exceed $g(\lambda N)$. In this regime the entropy
difference recovered by reverse hashing is larger.

\section{Conclusion}\label{sec:conclusion}
We have determined the energy-constrained quantum capacities
of three fundamental classes of bosonic Gaussian channels in
explicit low-noise regions. The optimality of product thermal
states at every block length resolves the regularization
problem in these regions, with the unconstrained capacities
following as a direct corollary. Our results also establish the optimality of one-way hashing
in both directions under suitable conditions and quantify the
benefits of classical assistance and joint coding at fixed
total energy. For thermal loss, reverse distillation can
outperform even the enhanced transmission rate achieved by
combining the channel with a zero-capacity pure-loss link.

A natural open question is how far thermal optimality extends
beyond the current regions. Another related challenge is to determine the two-way quantum capacity
in the presence of thermal noise. While reverse hashing is
optimal for pure loss even at finite energy \cite{pure},
improved lower bounds \cite{BP} and exact results under broader
assistance \cite{PPT} leave this problem open in general.

\smallskip
\noindent \textbf{Acknowledgments.~}This work was supported by UKRI through the Integrated Quantum Networks Research Hub (IQN, EP/Z533208/1). OpenAI ChatGPT (Astra 6.2-6.3) and Anthropic Claude (Opus 5.5) were used in developing the proofs, refining the results and editing the manuscript. The author takes full responsibility for the results.

\smallskip
\noindent\textbf{Note added.~}Several related results appeared
contemporaneously on the arXiv. Refs.~\cite{MaoFang,Bhalerao}
established single-letter capacity formulas for low-noise
finite-dimensional channels. In version~3 of their preprint,
Mele \emph{et al.}~\cite{Mele} derived the unconstrained
capacities of low-noise multimode Gaussian channels.
We follow a different approach, starting from the
energy-constrained problem for the three single-mode families
and obtaining their unconstrained capacities as direct
corollaries in the high-energy limit. Our results also cover
a wider range of gains for noisy amplification.
Zhuang~\cite{Zhuang} enlarged the region of thermal optimality
for thermal loss. In Appendix~\ref{ap:extension}, we combine
his receiver inequalities with our Gaussian environment
identity to extend this improvement to noisy amplification
and additive Gaussian noise.

\onecolumngrid

\clearpage

\begin{center}
{\large\bfseries Supplemental Material}\\[4pt]
{\normalsize Exact quantum capacities of low-noise bosonic Gaussian channels}
\end{center}
\medskip
\twocolumngrid
\setcounter{secnumdepth}{3}
\appendix
\setlength{\abovedisplayskip}{3.7pt plus 1.5pt minus 2pt}
\setlength{\belowdisplayskip}{3.7pt plus 1.5pt minus 2pt}
\setlength{\belowdisplayshortskip}{4pt plus 2pt minus 2pt}
\setlength{\jot}{1.5pt}
\setlength{\intextsep}{6pt plus 2pt minus 2pt}

\section{Summary of the proofs}\label{ap:overview}

\hd{The finite-energy bound.}
For a block input $\rho$, let $D_B$ and $D_E$ be the
relative entropies of the receiver and full environment outputs
with respect to those of $\theta_N^{\otimes n}$.
Lemma~\ref{lem:tangent} in Appendix~\ref{ap:relative} gives
\begin{equation}\label{eq:deficit}
 nJ(N)-\Ic(\rho,\E^{\otimes n})
 =D_B-D_E+J'(N)(nN-T_\rho).
\end{equation}
Thus Theorem~1 follows from $D_E\le D_B$ and $J'(N)\ge0$
(Fig.~\ref{fig:proofs}). For the thermal product, both terms
on the right of Eq.~\eqref{eq:deficit} vanish.

\hd{Comparing the outputs.}
In Appendix~\ref{ap:environment}, Lemma~\ref{lem:env} identifies
the environment's weighted quadratic form with the squared
$L^2$ norm of a Gaussian smoothing of the input heterodyne
density.
In Appendix~\ref{ap:inverse}, the variational bounds of
Lemma~\ref{lem:square} reduce the comparison with the receiver
density (Lemma~\ref{lem:comparison}) to an operator inequality.
Appendix~\ref{ap:interpolation} proves this inequality by following
the measurement through loss and amplification. In
Appendix~\ref{ap:transfer}, Lemma~\ref{lem:measurement} bounds
the squared norm by the receiver's quadratic form.
Lemma~\ref{lem:transfer}
uses complex interpolation on purifications to deduce
$D_E\le D_B$ at the same block length. Photon truncation and
energy-constrained continuity extend the comparison to every
input of finite mean energy.

\hd{From the comparison to capacity.}
Appendix~\ref{ap:condition} shows that $B_N\le1$ places the
smoothing parameter of Lemma~\ref{lem:env} in the range of
Lemma~\ref{lem:comparison}. Applying Eq.~\eqref{eq:deficit} to
number states of arbitrarily high energy forces $J'(N)\ge0$.
This proves Theorem~1. The threshold $B_N=1$ gives the curves in
Fig.~\ref{fig:regions}. Appendix~\ref{ap:energy} uses the tangent at
$N_*$ and time sharing to bound the capacity below threshold.
It then removes the energy constraint, treating the boundary
$B_\infty=1$ separately.

\hd{Distillation and joint coding.}
Appendix~\ref{ap:oneway} averages the affine bound over the
outcomes of a one-way protocol to prove optimality of forward
hashing. Exchanging the two modes gives the reverse result
under the corresponding test. For thermal loss, taking the
high-energy limit and using Corollary~\ref{cor:unconstrained}(b)
identifies the optimal reverse rate with the unassisted
capacity of the reciprocal amplifier. A separate reverse
teleportation argument proves two-way reciprocity for every
bath occupation.

In Appendix~\ref{ap:super}, a coherent signal of energy $t$
on the auxiliary link encodes the photon number of the main
input. By Lemma~\ref{lem:mod}, the receiver's entropy gain of
at least order $t\log(1/t)$ outweighs the $O(t)$ environmental
and energy costs for small $t$.

\hd{Larger regions.}
By reversing the order of loss and amplification,
we can apply Zhuang's receiver inequalities~\cite{Zhuang}
together with Lemmas~\ref{lem:tangent} and~\ref{lem:env}
in Appendix~\ref{ap:extension}.

\onecolumngrid
\vspace{6pt}
\noindent\begin{minipage}{\textwidth}
\centering
\begin{tikzpicture}[
  x=1cm,y=.835cm,
  box/.style={draw=black!55,fill=black!2,line width=.5pt,
    rounded corners=2pt,align=center,inner xsep=2pt,inner ysep=2.5pt,
    minimum height=.94cm,text width=3.79cm,font=\small},
  mid/.style={box,text width=5.06cm},
  proofstep/.style={box,draw=sea!85!black,fill=sea!5},
  result/.style={box,draw=sea!85!black,fill=sea!9,line width=.7pt},
  flow/.style={-{Stealth[length=4.3pt,width=4.5pt]},draw=black!75,
    line width=.65pt,rounded corners=3pt,shorten >=.6pt}
]
\node[box] (env) at (-6.45,0)
  {\textbf{App.~\ref{ap:environment} \enspace Lemma~\ref{lem:env}}\\
   Environment identity};
\node[box] (var) at (-2.15,0)
  {\textbf{App.~\ref{ap:inverse} \enspace Lemma~\ref{lem:square}}\\
   Variational bounds};
\node[box] (comp) at (2.15,0)
  {\textbf{Apps.~\ref{ap:inverse}--\ref{ap:interpolation} \enspace Lemma~\ref{lem:comparison}}\\
   Heterodyne comparison};
\node[box] (meas) at (6.45,0)
  {\textbf{App.~\ref{ap:transfer} \enspace Lemma~\ref{lem:measurement}}\\
   Measurement bound};
\draw[flow] (var) -- (comp);
\node[proofstep,text width=16.68cm,minimum height=.71cm] (quad) at (0,-1.51)
  {\textbf{Appendix~\ref{ap:transfer}}\quad
   Weighted quadratic comparison of the two outputs, Eq.~\eqref{eq:sm}};
\foreach \src in {env,comp,meas}
  \draw[flow] (\src.south) -- (\src.south |- quad.north);
\node[mid] (aff) at (-5.81,-3.02)
  {\textbf{App.~\ref{ap:relative} \enspace Lemma~\ref{lem:tangent}}\\
   Thermal cross entropies};
\node[mid] (rel) at (0,-3.02)
  {\textbf{App.~\ref{ap:transfer} \enspace Lemma~\ref{lem:transfer}}\\
   Relative entropy comparison};
\node[mid] (test) at (5.81,-3.02)
  {\textbf{App.~\ref{ap:condition} \enspace Low-noise test}\\
   Admissible smoothing parameter};
\draw[flow] (quad) -- (rel);
\node[result,text width=13.60cm,minimum height=.96cm] (thm) at (0,-4.73)
  {\textbf{Appendix~\ref{ap:condition} \enspace Theorem~1}\\
   Affine bound on coherent information and exact capacity at finite energy};
\foreach \src in {aff,rel,test}
  \draw[flow] (\src.south) -- (\src.south |- thm.north);
\node[proofstep] (energy) at (-6.45,-6.46)
  {\textbf{App.~\ref{ap:energy} \enspace Cor.~\ref{cor:tangent}--\ref{cor:unconstrained}}\\
   Bounds and $Q(\E)$};
\node[proofstep] (hash) at (-2.15,-6.46)
  {\textbf{App.~\ref{ap:oneway} \enspace Cor.~\ref{cor:hash}}\\
   Optimal one-way hashing};
\node[proofstep] (joint) at (2.15,-6.46)
  {\textbf{App.~\ref{ap:super} \enspace Cor.~\ref{cor:super}}\\
   Strict superadditivity};
\node[box] (mod) at (6.45,-6.46)
  {\textbf{App.~\ref{ap:super} \enspace Lemma~\ref{lem:mod}}\\
   Number modulation};
\foreach \dst in {energy,hash,joint}
  \draw[flow] (\dst.north |- thm.south) -- (\dst.north);
\draw[flow] (mod) -- (joint);
\node[proofstep,text width=5.80cm] (rev) at (-5.45,-8.14)
  {\textbf{App.~\ref{ap:oneway} \enspace Corollary~\ref{cor:reverse}}\\
   Optimal reverse rate at high energy};
\node[proofstep,text width=4.00cm] (lower) at (0,-8.14)
  {\textbf{Lower bound on $Q_2$}\\
   $R_{\rm rev}$ for both channels};
\node[box,text width=5.80cm] (rec) at (5.45,-8.14)
  {\textbf{App.~\ref{ap:oneway} \enspace Two-way reciprocity}\\
   Reverse teleportation};
\coordinate (hashout) at ([xshift=-.95cm]hash.south);
\draw[flow] (energy.south) -- (energy.south |- rev.north);
\draw[flow] (hashout) -- (hashout |- rev.north);
\draw[flow] (rev) -- (lower);
\draw[flow] (rec) -- (lower);
\draw[draw=black!35,line width=.4pt] (-8.36,-9.08) -- (8.36,-9.08);
\node[box,text width=5.03cm] (extinputs) at (-5.84,-10.01)
  {\textbf{Lemmas~\ref{lem:tangent} and~\ref{lem:env}}\\
   Zhuang's receiver inequalities~\cite{Zhuang}};
\node[result,text width=5.27cm] (extended) at (0,-10.01)
  {\textbf{App.~\ref{ap:extension} \enspace $B_N^{(\varphi)}\le1$}\\
   Larger regions for $Q(\E,N)$};
\node[proofstep,text width=5.03cm] (extlimits) at (5.84,-10.01)
  {\textbf{Cor.~\ref{cor:unconstrained}(b,c) and~\ref{cor:reverse}}\\
   Wider ranges for $Q(\E)$ and $R_{\rm rev}$};
\draw[flow] (extinputs) -- (extended);
\draw[flow] (extended) -- (extlimits);
\end{tikzpicture}

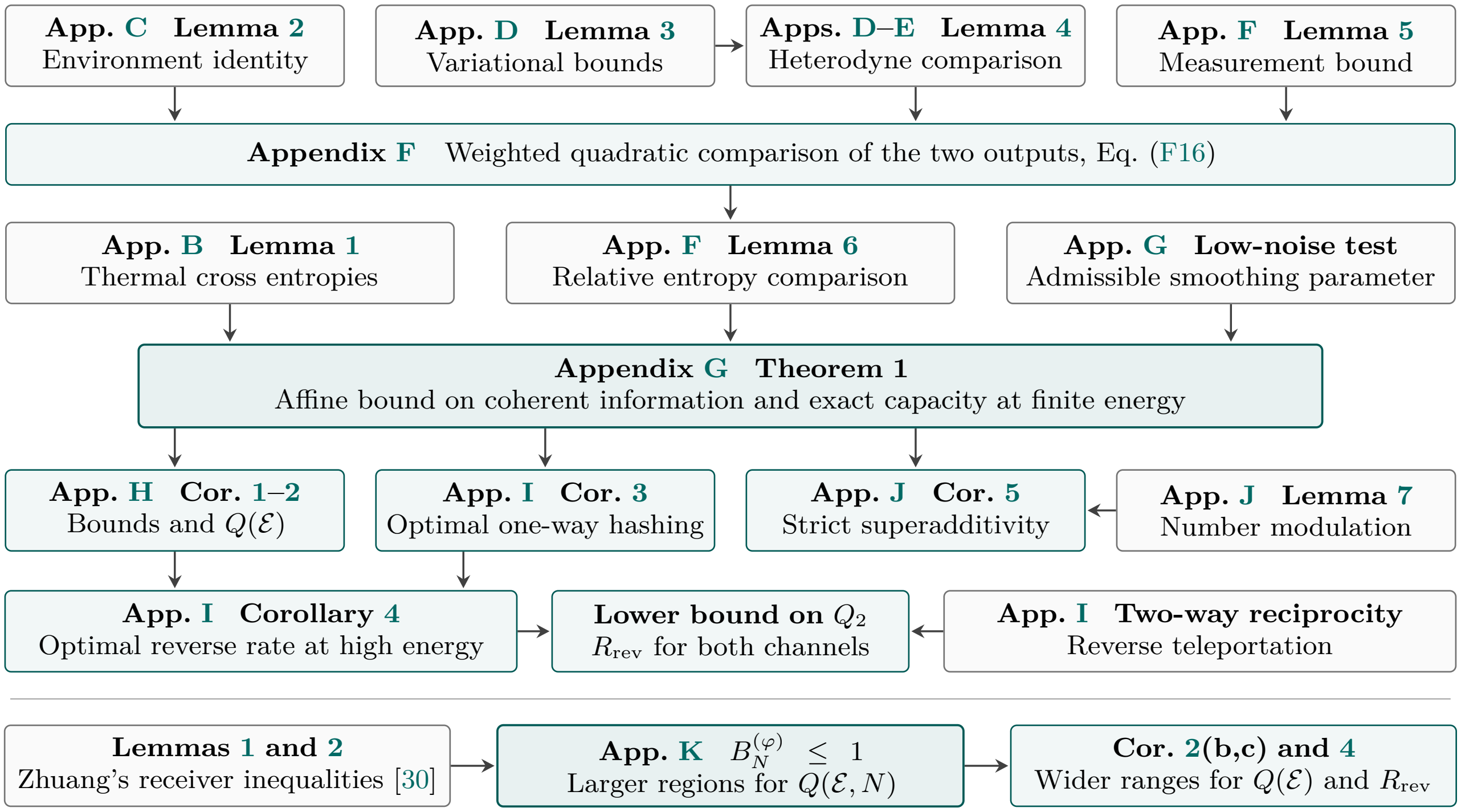
\captionof{figure}{Proof dependencies. Corollary~\ref{cor:reverse} uses
Corollaries~\ref{cor:unconstrained}(b) and~\ref{cor:hash}.
Two-way reciprocity holds independently of the low-noise test.
The bottom row shows how Appendix~\ref{ap:extension} extends the
capacity and reverse-distillation results.}
\label{fig:proofs}
\end{minipage}\par
\clearpage
\twocolumngrid

\section{Relative entropy and the input constraint}\label{ap:relative}
The aim is to bound coherent information against a thermal reference even when
the energy of an individual mode differs from the mean budget. Throughout,
$\theta_N=\sum_{j\ge0}N^j(1+N)^{-j-1}\op j$, where $\ket j$ is a Fock state.
We use the vacuum cascade \cite{SWAT}
\begin{equation}\label{eq:cascade}
 \E=\mathcal A_G\circ\LL_\ell,~~ G=1+v,\quad \ell=\tau/G,
\end{equation}
where $\LL$ denotes pure loss and $\mathcal A$ quantum-limited amplification.
The gain and vacuum noise of the cascade give exactly $(\tau,v)$.
Let $V:A\to BE$ be its isometry and $\Ec$ its complementary channel. Put
$\sigma_B=\E(\theta_N)=\theta_y$, $\sigma_E=\Ec(\theta_N)$.
For a state $\rho$ on $n$ input modes, write $\rho_B$ and $\rho_E$ for the
outputs across the whole block. Write $\Ic=S(\rho_B)-S(\rho_E)$ and $D$ for
quantum relative entropy. Under Eq.~\eqref{eq:test}, our goal is to
establish, for every finite-mean input $\rho$,
\begin{equation}\label{eq:relative}
 D(\rho_E\Vert\sigma_E\ot n)\le D(\rho_B\Vert\sigma_B\ot n).
\end{equation}
In particular, the comparison is against a \emph{fixed} thermal reference, and
$\rho$ need not have thermal or identical marginals.

\lemma{Thermal cross entropies}{lem:tangent}
For any input $\rho$ with finite total mean photon number
$T_\rho=\Tr[\rho\sum_{j=1}^n\NN_j]$,
\begin{equation}\label{eq:tangent}
\begin{aligned}
 &D(\rho_B\Vert\sigma_B\ot n)-D(\rho_E\Vert\sigma_E\ot n)\\
 &\quad=nJ(N)+J'(N)(T_\rho-nN)-\Ic(\rho,\E\ot n).
\end{aligned}
\end{equation}

\hd{Proof.}
We calculate the occupations of the two environmental modes
in the basis that diagonalizes the reference. Let $e,h$ denote
independent vacuum modes. For input mode $a$, choose the phases
of the cascade so that
\begin{subequations}\label{eq:cascade-modes}
\begin{align}
 d&=\sqrt\ell\,a+\sqrt{1-\ell}\,e,&
 f&=\sqrt{1-\ell}\,a-\sqrt\ell\,e, \label{eq:loss-b}\\
 b&=\sqrt G\,d+\sqrt v\,h^\dagger,&
 q&=\sqrt v\,d^\dagger+\sqrt G\,h . \label{eq:gain-b}
\end{align}
\end{subequations}
The receiver keeps $b$ and the environment keeps $f,q$.
For \emph{any} input of mean occupation $t$, vacuum averaging gives
\begin{subequations}\label{eq:cascade-moments}
\begin{align}
 A_t&=\langle f^\dagger f\rangle=(1-\ell)t, \label{eq:moment-A}\\
 B_t&=\langle q^\dagger q\rangle=v(\ell t+1), \label{eq:moment-B}\\
 C_t&=\langle f q\rangle=\sqrt{v\ell(1-\ell)}\,t. \label{eq:moment-C}
\end{align}
\end{subequations}
In the last line the vacuum contribution from $e$ cancels the
commutator contribution from $a$. For a real squeeze parameter $r$
put $f_r=f\cosh r-q^\dagger\sinh r$ and
$q_r=q\cosh r-f^\dagger\sinh r$. Their occupations are
\begin{subequations}\label{eq:squeezed-moments}
\medmuskip=2mu\relax
\thickmuskip=3mu\relax
\thinmuskip=2mu\relax
\begin{align}
 U_r(t)&=A_t\cosh^2r+(B_t+1)\sinh^2r-C_t\sinh2r, \label{eq:squeezed-U}\\
 W_r(t)&=B_t\cosh^2r+(A_t+1)\sinh^2r-C_t\sinh2r . \label{eq:squeezed-W}
\end{align}
\end{subequations}
For a thermal input the state is centered Gaussian with only the
pair correlation $C_t$ between the two modes. Choosing
$\tanh 2r_t=2C_t/(1+A_t+B_t)$ sets $\langle f_{r_t}q_{r_t}\rangle=0$.
The transformed state is therefore a product of thermal states.
Indeed, with $y_t=\tau t+v$ and $\Delta_t$ from Eq.~\eqref{eq:occup},
\begin{subequations}\label{eq:diagonal-moments}
\begin{gather}
 U_{r_t}(t)-W_{r_t}(t)=A_t-B_t=t-y_t, \label{eq:diagonal-difference}\\
 \begin{aligned}
   1+U_{r_t}(t)+W_{r_t}(t)
 &=\sqrt{(1+A_t+B_t)^2-4C_t^2}\\
   &=\Delta_t .
 \end{aligned} \label{eq:diagonal-sum}
\end{gather}
\end{subequations}
It follows that these occupations are precisely $u(t),w(t)$.
Substitution into Eq.~\eqref{eq:occup} gives
\begin{equation}\label{eq:ident}
 u(1+w)=\delta N,~~ w(1+u)=v(N+1).
\end{equation}
Both reference occupations are positive.

For fixed $r$, both $U_r(t)$ and $W_r(t)$ are affine in $t$.
Their partial derivatives in $r$ coincide and equal
$(1+A_t+B_t)\sinh 2r-2C_t\cosh 2r$, which vanishes at $r_t$.
Differentiating $u(t)=U_{r_t}(t)$ and $w(t)=W_{r_t}(t)$ at $N$
therefore gives the exact fixed-basis identities
\begin{subequations}\label{eq:affine-occup}
\begin{align}
 U_{r_N}(t)&=u(N)+u'(N)(t-N), \label{eq:affine-u}\\
 W_{r_N}(t)&=w(N)+w'(N)(t-N). \label{eq:affine-w}
\end{align}
\end{subequations}
They remain true for the occupations of a nonthermal input
because the three moments above depend only on $t$.

The geometric probabilities of $\theta_s$ give
$-\log_2\theta_s=g(s)\I+g'(s)(\NN-s\I)$ for $s>0$.
Consequently, for each input marginal, the receiver cross entropy
minus the environmental cross entropy equals $J(N)+J'(N)(t-N)$.
Logarithms of product references add. Summing over the modes and
subtracting the output entropy difference proves
Eq.~\eqref{eq:tangent}.\hfill$\square$

\section{A Gaussian quadratic form for the environment}\label{ap:environment}
Use the Gaussian measure $\mu(\dd x)=\pi^{-k}e^{-|x|^2}\dd^{2k}x$
on $\C^k$. For $0\le b\le1$ the Ornstein--Uhlenbeck operator
\begin{equation}\label{eq:ou}
 P_b f(x)=\int f(bx+\sqrt{1-b^2}\,z)\,\mu(\dd z)
\end{equation}
is self-adjoint in $L^2(\mu)$ and $P_aP_b=P_{ab}$ by the joint Gaussian law.
For any positive trace-class $T$ on $k$ modes define the heterodyne density relative to
$\mu$, in units with heterodyne variance $S$, by
\begin{equation}\label{eq:p}
 p_{T,S}(x)=S^k e^{|x|^2}\bra{\sqrt S\,x}T\ket{\sqrt S\,x}.
\end{equation}
Here the ket is a normalized product coherent state. In particular
$\int p_{T,S}\,\dd\mu=\Tr T$ and $p_{\theta_{S-1}\ot k,S}=1$.
Write $\qf(X\Vert\sigma)=\|\sigma^{-1/4}X\sigma^{-1/4}\|_2^2$ on the reference support.

\lemma{Gaussian environment identity}{lem:env}
Let $S_0=N+1$ and $\cosh^2 r=(N+y+1+\Delta)/(2\Delta)$.
Define $b>0$ by $b^2=C/N$, where
\begin{equation}\label{eq:b}
 C=\cosh^2r\,\sqrt{u(u+1)}+\sinh^2r\,\sqrt{w(w+1)}.
\end{equation}
If $0<b<1$, then for every positive $T$ of finite Fock support,
\begin{equation}\label{eq:env}
 \qf(\Ec\ot k(T)\Vert\sigma_E\ot k)=\|P_b p_{T,S_0}\|_{L^2(\mu)}^2.
\end{equation}

\hd{Proof.}
Let $\theta=\theta_N\ot k$, $\Omega=\Omega_{RB}\ot k$ and
$X=\theta^{-1/2}T^{\mathsf T}\theta^{-1/2}$, with transpose in the number basis.
Apply $V\ot k$ to the input halves of the canonical purification of $\theta$.
Inserting $X$ on the reference and tracing out $RB$ gives $\Ec\ot k(T)$.
To see the transpose explicitly, write the input purification as
$\sum_{\mathbf n}\sqrt{\theta_{\mathbf n}}\ket{\mathbf n}\ket{\mathbf n}$.
Contracting its first leg with $X$ inserts
$\sqrt{\theta}X^{\mathsf T}\sqrt{\theta}=T$ on the second.
A Schmidt expansion across $RB:E$ with squared coefficients $\lambda_i$ gives
\begin{equation}\label{eq:schmidt}
\begin{aligned}
 \qf(\Ec\ot k(T)\Vert\sigma_E\ot k)
 &=\sum_{ij}\sqrt{\lambda_i\lambda_j}\,
       |\langle i|(X\otimes\I_B)|j\rangle|^2\\
 &=\Tr[\sqrt\Omega(X\otimes\I_B)\sqrt\Omega(X\otimes\I_B)] .
\end{aligned}
\end{equation}
This equals the expectation of $X_R\otimes\overline X_{R'}$ in the vectorized
square root $\ket{\sqrt\Omega}$ after tracing out $BB'$.

For one copy, $\Omega_{RB}=\Omega_N$ has thermal marginals
of means $N,y$ and pair correlation $\sqrt{\tau N(N+1)}$.
Thus $\Omega_{RB}=U_r(\theta_u\otimes\theta_w)U_r^\dagger$ with
$U_r^\dagger a_R U_r=\cosh r\,a_R+\sinh r\,a_B^\dagger$ and the analogous
formula with $R,B$ exchanged. Indeed the means are $u+\Delta\sinh^2r=N$ and
$w+\Delta\sinh^2r=y$, and the pair correlation is $\Delta\cosh r\sinh r$.
Thus $\ket{\sqrt{\Omega_{RB}}}$ is obtained by applying $U_r\otimes\overline U_r$
to the canonical purifications of $\theta_u,\theta_w$. Each purification of a thermal
mode of population $t$ has correlation $\sqrt{t(t+1)}$ between its annihilation
operators. The two input pairs are independent. The $RR'$ marginal is
centered Gaussian with both populations $N$, pair correlation $C$ in \eqref{eq:b},
and zero phase-insensitive cross correlation. All single-mode anomalous moments
vanish. By matching these moments it is the mixture of product coherent states
$\ket{\sqrt N\,x}\otimes\ket{\sqrt N\,\bar y'}$ where $x,y'$ are standard circular
Gaussians with $\mathbb E[x\overline{y'}]=b^2$.

Finally $\theta_N^{-1/2}\ket{\sqrt N\,x}
=\sqrt{N+1}\,e^{|x|^2/2}\ket{\sqrt{N+1}\,x}$ by the Fock expansion.
For $k$ copies, \eqref{eq:schmidt} is therefore the expectation of
$p_{T,S_0}(\bar x)p_{T,S_0}(\overline{y'})$ for $k$ independent Gaussian pairs.
Conjugation preserves their joint law. The expectation equals
$\langle p_{T,S_0},P_{b^2}p_{T,S_0}\rangle=\|P_bp_{T,S_0}\|_2^2$.
\hfill$\square$

\section{Reduction to an inverse operator inequality}\label{ap:inverse}

Lemma~\ref{lem:env} expresses the environmental quadratic form
through the smoothed input density $P_b p_{T,S_0}$. Our goal is
to control its $L^2(\mu)$ norm by a measurement on the receiver.
The main difficulty is that the joint operator on the receiver
and environment may have support outside the range of the
channel isometry. We first show how an inequality on the
input space gives an operator bound on the entire output space.

\subsection{Variational estimates}

\lemma{Two variational inequalities}{lem:square}
Let $V:\HH_1\to\HH_2$ be an isometry. Let $M$ on $\HH_1$
and $Y$ on $\HH_2$ be bounded, strictly positive operators
with bounded inverses. Then
\begin{equation}\label{eq:compression}
 V^\dagger Y^{-1}V\le M^{-1}
 \quad\Longrightarrow\quad VMV^\dagger\le Y.
\end{equation}
Also let $\mathcal T(h)=\int h\,\dd\Pi$ be integration against
a normalized positive operator-valued measure. For bounded $f$
and bounded real $\beta\ge\varepsilon>0$,
\begin{equation}\label{eq:symbol}
 \mathcal T(f)^\dagger\mathcal T(\beta)^{-1}\mathcal T(f)
 \le\mathcal T(|f|^2/\beta).
\end{equation}

\hd{Proof.}
For a bounded operator $H\ge m\I$ with $m>0$, the difference
between $\langle w,H^{-1}w\rangle$ and
$2\Re\langle z,w\rangle-\langle z,Hz\rangle$ is the square
$\|H^{1/2}z-H^{-1/2}w\|^2$. It vanishes at $z=H^{-1}w$, so
\begin{equation}\label{eq:var}
 \langle w,H^{-1}w\rangle=
 \sup_z\{2\Re\langle z,w\rangle-\langle z,Hz\rangle\}.
\end{equation}
For any $u\in\HH_2$, apply Eq.~\eqref{eq:var} first with
$w=V^\dagger u$ and $H=M^{-1}$. The hypothesis of
Eq.~\eqref{eq:compression} gives
$\langle z,M^{-1}z\rangle\ge\langle Vz,Y^{-1}Vz\rangle$.
Consequently,
\begin{equation}\label{eq:variational-lift}
\begin{aligned}
 &\langle u,VMV^\dagger u\rangle\\
 &=\sup_{z\in\HH_1}
 \{2\Re\langle Vz,u\rangle-\langle z,M^{-1}z\rangle\}\\
 &\le\sup_{v\in\operatorname{ran}V}
 \{2\Re\langle v,u\rangle-\langle v,Y^{-1}v\rangle\}\\
 &\le\sup_{v\in\HH_2}
 \{2\Re\langle v,u\rangle-\langle v,Y^{-1}v\rangle\}\\
 &=\langle u,Yu\rangle .
\end{aligned}
\end{equation}
The last step uses Eq.~\eqref{eq:var} with $H=Y^{-1}$.
Enlarging the domain of the supremum is what allows $u$ to
be an arbitrary output vector.

For the second assertion, first take simple functions $f$
and $\beta$ on a common partition with values $f_i,\beta_i$
and effects $\Pi_i$. For arbitrary vectors $z,u$ in the
measurement space, positivity gives
\begin{equation}\label{eq:measurement-square}
 0\le\sum_i\left\|\Pi_i^{1/2}
 \left(\sqrt{\beta_i}\,z-\frac{f_i}{\sqrt{\beta_i}}u\right)
 \right\|^2 .
\end{equation}
Expanding the squares and collecting the terms linear in $z$
gives
\begin{equation}\label{eq:povm-square}
\begin{aligned}
 &2\Re\langle z,\mathcal T(f)u\rangle
 -\langle z,\mathcal T(\beta)z\rangle\\
 &~~\le\langle u,\mathcal T(|f|^2/\beta)u\rangle .
\end{aligned}
\end{equation}
Uniform approximation by simple functions with
$\beta_i\ge\varepsilon$ preserves this inequality, since
$|f|^2/\beta$ also converges uniformly under these
approximations. Normalization implies
$\mathcal T(\beta)\ge\varepsilon\I$. We may therefore take
the supremum over $z$ using Eq.~\eqref{eq:var} with
$w=\mathcal T(f)u$ and $H=\mathcal T(\beta)$. This proves
Eq.~\eqref{eq:symbol} for every $u$.\hfill$\square$

\subsection{Comparing the two heterodyne densities}

Return to the isometry of Eq.~\eqref{eq:cascade} and write
$V_k=V^{\otimes k}$. For an arbitrary positive trace-class
operator $\omega$ on $B^kE^k$, put
\begin{equation}\label{eq:compressed-input}
 T=V_k^\dagger\omega V_k,~~
 \omega_B=\Tr_{E^k}\omega .
\end{equation}
The compression has trace
$\Tr T=\Tr[\omega V_kV_k^\dagger]\le\Tr\omega$.
In particular, the two heterodyne densities can have
different total masses. We use the input and output
reference variances $S_0=N+1$ and $S_f=y+1$ and write
$p_0=p_{T,S_0}$ and $q=p_{\omega_B,S_f}$. Both densities
are nonnegative and integrable with respect to $\mu$.

\lemma{Comparison of heterodyne densities}{lem:comparison}
Let $a>0$ satisfy $a^2=\tau(N+1)/(y+1)$. For every $k$ and
every $\omega$ as above, if
\begin{equation}\label{eq:btest}
 0<b^2\le\frac{\tau(N+1)}{\tau N+2-\tau+3v},
\end{equation}
then
\begin{equation}\label{eq:heterodyne-comparison}
 \|P_b p_0\|_{L^2(\mu)}\le\|q\|_{L^2(\mu)} .
\end{equation}
Here $b$ can be any positive parameter satisfying
Eq.~\eqref{eq:btest}. In particular, $S_f-\tau S_0=\delta>0$
and $\tau N+2-\tau+3v-S_f=\delta+v>0$ imply $0<b<a<1$.

\hd{Proof by duality.}
The claim is immediate if $\|q\|_2=\infty$. Otherwise we
test $P_b p_0$ against bounded functions. This avoids any
initial assumption of square integrability on the input side.
For a bounded symbol $f$ define the operator
\begin{subequations}\label{eq:toe}
\begin{align}
 \mathcal T_S(f)&=\int_{\C^k} f(z/\sqrt S)\op{z}\,
              \frac{\dd^{2k}z}{\pi^k}, \label{eq:toe-operator}\\
 \Tr[T\,\mathcal T_S(f)]&=\int p_{T,S} f\,\dd\mu .
 \label{eq:toe-density}
\end{align}
\end{subequations}
The first integral is understood in the weak sense. The
coherent-state resolution of the identity gives
$\mathcal T_S(1)=\I$, so this is a normalized measurement
as in Lemma~\ref{lem:square}. In the trace, the substitution
$z=\sqrt S\,x$ produces the Jacobian $S^k$ and yields the
second line by Eq.~\eqref{eq:p}.

Let $h=d+\phi$ with $d>0$, $\phi$ real, smooth and compactly
supported, and $0<m\le h\le L_h$. For independent
$X,Z\sim\mu$, the pair $(X,bX+\sqrt{1-b^2}Z)$ is invariant
under interchange of its entries. Thus
\begin{equation}\label{eq:duality-ou}
 \int h\,P_b p_0\,\dd\mu=\int p_0\,P_b h\,\dd\mu .
\end{equation}
Both integrals are finite because $p_0\in L^1(\mu)$ and $h$
is bounded. This argument extends the usual $L^2$ symmetry
of the Gaussian kernel to the pairing needed here.

\hd{The inverse inequality.}
For an exponent $p_f\in[1,2]$ put
$\beta_f=(P_{b/a}(h^{p_f}))^{1/p_f}$ and define
\begin{subequations}\label{eq:bounds}
\begin{align}
 M_0&=\mathcal T_{S_0}(P_b h), \label{eq:initial-symbol}\\
 M_f&=\mathcal T_{S_f}(\beta_f). \label{eq:final-symbol}
\end{align}
\end{subequations}
Since the Gaussian kernels preserve constants and order,
both symbols lie between $m$ and $L_h$. The two operators
therefore lie between $m\I$ and $L_h\I$ on their respective
spaces. We show that it suffices to find such an exponent
for which
\begin{equation}\label{eq:inverse}
 (\E^{\otimes k})^*(M_f^{-1})\le M_0^{-1}.
\end{equation}
The left side is $V_k^\dagger(M_f^{-1}\otimes\I_{E^k})V_k$.
Lemma~\ref{lem:square}, with $Y=M_f\otimes\I_{E^k}$, converts
this input inequality into the full output inequality
\begin{equation}\label{eq:positive-order}
 V_k M_0 V_k^\dagger\le M_f\otimes\I_{E^k}.
\end{equation}
Taking its trace against $\omega$ now gives
\begin{equation}\label{eq:dual}
\begin{aligned}
 \int h\,P_b p_0\,\dd\mu
 &=\Tr[T M_0]=\Tr[\omega V_k M_0 V_k^\dagger]\\
 &\le\Tr[\omega_B M_f]=\int q\,\beta_f\,\dd\mu\\
 &\le\|q\|_2\|\beta_f\|_2 .
\end{aligned}
\end{equation}
The first equality uses Eqs.~\eqref{eq:toe-density}
and~\eqref{eq:duality-ou}. The order in
Eq.~\eqref{eq:positive-order} is essential because the test
operator $\omega$ need not be supported on the isometry
range.

The restriction $p_f\le2$ enters through Jensen's inequality.
The power $2/p_f$ is convex, and hence
\begin{equation}\label{eq:dual-jensen}
 \beta_f^2=(P_{b/a}(h^{p_f}))^{2/p_f}\le P_{b/a}(h^2).
\end{equation}
Integrating and using invariance of $\mu$ gives
$\|\beta_f\|_2\le\|h\|_2$, including equality at $p_f=2$.

\hd{Removing the positivity restriction.}
Write $u=P_b p_0$. For a smooth, compactly supported
complex function $\varphi$ and $\varepsilon>0$, the test
$h_\varepsilon=(|\varphi|^2+\varepsilon^2)^{1/2}$ is smooth
and equals $\varepsilon$ outside a compact set. Since
$u\ge0$, Eq.~\eqref{eq:dual} implies
\begin{equation}\label{eq:dual-limit}
 \left|\int \bar\varphi\,u\,\dd\mu\right|
 \le\int h_\varepsilon u\,\dd\mu
 \le\|q\|_2\sqrt{\|\varphi\|_2^2+\varepsilon^2}.
\end{equation}
Let $\varepsilon\downarrow0$. By density and the Riesz
representation theorem the pairing is represented by an
$L^2(\mu)$ function of norm at most $\|q\|_2$. Its integrals
against all smooth compactly supported tests agree with
those of $u\in L^1(\mu)$, so the two functions agree almost
everywhere. This proves Eq.~\eqref{eq:heterodyne-comparison}
provided we establish Eq.~\eqref{eq:inverse} for each strictly
positive test. We now construct the required interpolation.

\section{Interpolation along loss and amplification}\label{ap:interpolation}

We complete the proof of Lemma~\ref{lem:comparison}. To prove
Eq.~\eqref{eq:inverse}, we propagate the measurement operator
along the vacuum cascade of Eq.~\eqref{eq:cascade}. Taking an
inverse introduces a positive quadratic term in the generator.
We compensate for this term by increasing the exponent of the
test function. The low-noise condition ensures that the final
exponent is at most two, as required by Eq.~\eqref{eq:dual-jensen}.

\subsection{Choice of the interpolation}

Use a local time $s$ starting at zero on each segment. On the
first segment let $\Phi_s=\LL_{e^{-s}}^{\otimes k}$ with
$0\le s\le-\ln\ell$. On the second let
$\Phi_s=\mathcal A_{e^s}^{\otimes k}$ with $0\le s\le\ln G$.
Denote the current thermal heterodyne variance by $S$ and put
$S_\ell=1+\ell N$. The smoothing parameter $c$ and the variance
follow the paths
\begin{equation}\label{eq:path}
\begin{array}{c|c@{\quad}c}
 & S & c\\ \hline
 \text{loss} & 1+e^{-s}N & b\sqrt{S/(e^{-s}S_0)}\\
 \text{amplification} & e^s S_\ell & b/a .
\end{array}
\end{equation}
Indeed, $G S_\ell=1+v+\tau N=S_f$ and
$a^2=\ell S_0/S_\ell$. Thus $c$ starts at $b$, reaches
$b/a$ at the end of loss and remains there during gain.
Put $\epsilon=1$ for loss and $\epsilon=0$ for gain. Direct
differentiation gives
\begin{equation}\label{eq:smoothing-speed}
 \frac{\dd}{\dd s}\ln c^2=\frac{\epsilon}{S}.
\end{equation}
The strict inequality $b<a$ keeps the entire path away from
the singular value $c=1$.

For the test $h$ of Appendix~\ref{ap:inverse} and an exponent
$p=p(s)$ starting at $1$, define
\begin{subequations}\label{eq:interpolating-operators}
\begin{align}
 H_{s,p}&=P_c(h^p),~~ \beta_{s,p}=H_{s,p}^{1/p},
 \label{eq:interp-symbol}\\
 M_s&=\mathcal T_S(\beta_{s,p(s)}),~~ Y_s=M_s^{-1}.
 \label{eq:interp-operator}
\end{align}
\end{subequations}
We carry the final value of $p$ on the loss segment into the
gain segment. The initial and final operators are then $M_0$
and $M_f$ of Eq.~\eqref{eq:bounds}, and both segments have
the same operator $M_\ell$ at their junction. All the $M_s$
satisfy $m\I\le M_s\le L_h\I$. We often suppress $s,p$ in
$H,\beta,M,Y$. We use natural logarithms in the interpolation.

\subsection{Gaussian entropy and the derivative in the exponent}

We first quantify how much the symbol increases when $p$
increases at fixed $c$. For $x\in\C^k$ put
$r=\sqrt{1-c^2}$ and $U=cx+rZ$ with $Z\sim\mu$. Then
\begin{equation}\label{eq:tilted-density}
 H(x)=\mathbb E[h(U)^p],\quad
 F(Z)=\frac{h(U)^p}{H(x)},\quad \mathbb E[F]=1.
\end{equation}
The test is bounded above and away from zero, so we can
differentiate under the expectation. Using
$\ln\beta=(\ln H)/p$ and $\ln F=p\ln h(U)-\ln H$ gives
\begin{equation}\label{eq:entropy-derivative}
\begin{aligned}
 p^2\partial_p\ln\beta
 &=p\,\frac{\mathbb E[h(U)^p\ln h(U)]}{H}-\ln H\\
 &=\mathbb E[F\ln F].
\end{aligned}
\end{equation}
For any $d_0\in\C^k$, completing the square in the Gaussian
density shows that
$\exp(2\Re d_0^\dagger Z-\|d_0\|^2)$ integrates to one.
The relative entropy of $F\,\dd\mu$ with respect to this
shifted Gaussian is nonnegative. Therefore
\begin{equation}\label{eq:gaussian-variational}
 \mathbb E[F\ln F]\ge
 2\Re d_0^\dagger\mathbb E[ZF]-\|d_0\|^2 .
\end{equation}
Choosing $d_0=\mathbb E[ZF]$ gives the lower bound
$\|\mathbb E[ZF]\|^2$.

For $x_j=u_j+i v_j$, write
$\partial_j=(\partial_{u_j}-i\partial_{v_j})/2$ and
$\bar\partial_j=(\partial_{u_j}+i\partial_{v_j})/2$.
Set $|\bar\partial f|^2=\sum_j|\bar\partial_j f|^2$.
Since $\partial_{\bar z_j} e^{-|z|^2}=-z_j e^{-|z|^2}$,
Gaussian integration by parts gives
\begin{equation}\label{eq:score-calculation}
\begin{aligned}
 \mathbb E[Z_j F]
 &=\mathbb E[\partial_{\bar Z_j}F]
 =\frac{r}{H(x)}\,\mathbb E[(\bar\partial_j h^p)(U)]\\
 &=\frac{r}{c}\,\bar\partial_j\ln H(x).
\end{aligned}
\end{equation}
The factors $r$ and $c$ arise from differentiating $U$ in
$Z$ and $x$, respectively. Combining the components and
using $\ln H=p\ln\beta$ yields
\begin{subequations}\label{eq:ent}
\begin{align}
 \mathbb E[ZF]&=\frac{\sqrt{1-c^2}}{c}\bar\partial\ln H,
 \label{eq:gaussian-score}\\
 \partial_p\ln\beta
 &\ge\frac{1-c^2}{c^2}|\bar\partial\ln\beta|^2 .
 \label{eq:entropy-gradient}
\end{align}
\end{subequations}
This estimate controls the gradient in all $k$ modes even
when $h$ couples their heterodyne outcomes.

\subsection{Evolution of the heterodyne measurement}

Let $L$ be the Gaussian generator in the scaled coordinates,
\begin{equation}\label{eq:ou-generator}
 L=\sum_{j=1}^k\left[\partial_j\bar\partial_j
 -\tfrac12(x_j\partial_j+\bar x_j\bar\partial_j)\right].
\end{equation}
In the convention of Eq.~\eqref{eq:ou},
$P_{e^{-t/2}}=e^{tL}$. To check the factor of two, expand
$f(e^{-t/2}x+\sqrt{1-e^{-t}}Z)$ at $t=0$ and average.
The mean shift is $-tx/2+O(t^2)$, while each real component
of the centered increment has variance $t/2+O(t^2)$.
Its second-order contribution is $t/4$ times the real
Laplacian, which equals $t\sum_j\partial_j\bar\partial_j$.
The Gaussian composition rule then gives the semigroup.

To derive the measurement evolution, consider a time step
$t$ wholly within one segment. In unscaled coordinates the
heterodyne outcome $z$ is transformed in law according to
\begin{equation}\label{eq:heterodyne-step}
 z\longmapsto
 \begin{cases}
 e^{-t/2}z+\sqrt{1-e^{-t}}\,Z,&\text{loss},\\
 e^{t/2}z,&\text{gain},
 \end{cases}
\end{equation}
where $Z$ is an independent standard circular Gaussian.
For a coherent input $\ket{\alpha}$ the initial outcome is
$\alpha+Z_0$ with $Z_0\sim\mu$. Loss sends the state to
$\ket{e^{-t/2}\alpha}$, giving unit heterodyne variance.
Amplification produces a displaced thermal state of mean
amplitude $e^{t/2}\alpha$ and thermal population $e^t-1$,
giving variance $e^t$. Both distributions agree with
Eq.~\eqref{eq:heterodyne-step}. This verifies the equality
of the two measurement operators on every coherent-state
diagonal for each bounded test. For a bounded operator $X$,
the power series of $e^{|\alpha|^2}\bra{\alpha}X\ket{\alpha}$
in $\alpha,\bar\alpha$ determines all its Fock matrix elements.
The measurement law thus holds for arbitrary input states.

Write $S_+=S(s+t)$. Dividing the initial and final outcomes
by $\sqrt S$ and $\sqrt{S_+}$, respectively, gives a Gaussian
kernel with correlation $\rho_t$ satisfying
\begin{equation}\label{eq:measurement-correlation}
 \rho_t^2=
 \begin{cases}
 \displaystyle\frac{e^{-t}S}{1+e^{-t}(S-1)},&\text{loss},\\
 1,&\text{gain}.
 \end{cases}
\end{equation}
For loss, the added variance is $(1-e^{-t})/S_+=1-\rho_t^2$.
For gain, both the amplitude and $\sqrt S$ are multiplied
by $e^{t/2}$. Consequently, for a varying symbol $f_s$,
\begin{equation}\label{eq:measurement-transport}
 \Phi_t^*\big(\mathcal T_{S_+}(f_{s+t})\big)
 =\mathcal T_S(P_{\rho_t}f_{s+t}).
\end{equation}
Let $\mathcal G$ denote the Heisenberg generator of $\Phi_t$,
initially evaluated between finite Fock vectors. Since
$-\ln\rho_t^2=\epsilon t/S+O(t^2)$, differentiation at
$t=0$ gives
\begin{equation}\label{eq:move}
 (\partial_s+\mathcal G)\mathcal T_S(f_s)
 =\mathcal T_S\big(\partial_s f_s+\epsilon Lf_s/S\big).
\end{equation}
On the left, the derivative includes the change of $S$.
On the right, $\partial_s f_s$ acts at a fixed scaled
coordinate. We use this identity for smooth functions equal
to a constant plus a rapidly decreasing function.

\subsection{Choosing the exponent}

Set $\mathcal D_s=\partial_s+\epsilon L/S$ on scalar
functions. First hold $p$ fixed. Since
$H_{s,p}=\exp[-(\ln c^2)L]h^p$, Eq.~\eqref{eq:smoothing-speed}
gives $\mathcal D_s H_{s,p}=0$. For real positive $\beta$,
the second-order part of $L$ gives the chain rule
\begin{equation}\label{eq:diffusion-rule}
 L(\beta^p)=p\beta^{p-1}L\beta+
 p(p-1)\beta^{p-2}|\bar\partial\beta|^2 .
\end{equation}
Substituting $H_{s,p}=\beta_{s,p}^p$ and dividing by
$p\beta^{p-1}$ therefore yields
\begin{equation}\label{eq:fixed-p-symbol}
 \left.\mathcal D_s\beta\right|_{p\ {\rm fixed}}
 =-\frac{\epsilon(p-1)}{S}
       \frac{|\bar\partial\beta|^2}{\beta}.
\end{equation}
Letting $p$ vary adds $p'\partial_p\beta$ to the derivative.
For a nondecreasing $p$, Eq.~\eqref{eq:entropy-gradient}
then gives
\begin{equation}\label{eq:chain}
\begin{aligned}
 \mathcal D_s\beta
 &=p'\beta\,\partial_p\ln\beta
   -\frac{\epsilon(p-1)}S\frac{|\bar\partial\beta|^2}{\beta}\\
 &\ge\left[p'\frac{1-c^2}{c^2}-\frac{\epsilon(p-1)}S\right]
          \frac{|\bar\partial\beta|^2}{\beta}.
\end{aligned}
\end{equation}
Each derivative of the symbol at $z/\sqrt S$ contributes
a factor $1/\sqrt S$. To match the quadratic term from the
inverse, we set the bracket equal to $1/S$. This gives
\begin{equation}\label{eq:exponent-ode}
 p'=\frac{[1+\epsilon(p-1)]c^2}{(1-c^2)S}.
\end{equation}
The equation is linear in $p$ with bounded coefficients on
each segment. Starting from $p=1$, the solution is finite and
nondecreasing. We only need the upper bound $p_f\le2$ at
the endpoint. By positivity of the measurement map and
Eq.~\eqref{eq:move},
\begin{equation}\label{eq:positive-drift}
 (\partial_s+\mathcal G)M_s
 \ge \frac1S\mathcal T_S\left(
          \frac{|\bar\partial\beta|^2}{\beta}\right).
\end{equation}

\subsection{Generators and domains}

We give the details needed to differentiate $Y_s$ along the
two channels. Write $a_j$ for the annihilation operator on
mode $j$, and take $J_j=a_j$ during loss and $J_j=a_j^\dagger$
during gain. The relevant Heisenberg generator is
\begin{equation}\label{eq:heisenberg-generator}
 \mathcal G(X)=\sum_{j=1}^k\left(
 J_j^\dagger XJ_j-\tfrac12\{J_j^\dagger J_j,X\}\right).
\end{equation}
We first verify this formula and the convergence needed in
trace pairings, then identify a common domain for the products
of operators appearing in it.

\hd{Evolution on matrix units.}
For a single mode set $E_{jl}=\ket j\!\bra l$ and
$\lambda=e^{-s}$. The beam splitter sends $\ket j$ with a
vacuum bath to a superposition of $\ket{j-m}\ket m$ with
binomial amplitudes. Tracing out the bath gives
\begin{equation}\label{eq:loss-matrix}
\begin{aligned}
 \LL_{\lambda}(E_{jl})
 &=\sum_{m=0}^{\min(j,l)} u_{jm}u_{lm}\,E_{j-m,l-m},\\
 u_{jm}&=\sqrt{\binom jm\lambda^{j-m}(1-\lambda)^m}.
\end{aligned}
\end{equation}
For gain, the two-mode squeezer maps the vacuum pair to
$\sqrt\lambda\sum_{m\ge0}(1-\lambda)^{m/2}\ket m\ket m$.
To see the coefficients for input $\ket j$, let $U$ be the
squeezer and $a,e$ the signal and bath annihilation operators.
With the phases chosen as in Appendix~\ref{ap:relative},
$U a^\dagger U^\dagger=(a^\dagger-\sqrt{1-\lambda}\,e)/
\sqrt\lambda$. On the squeezed vacuum $e$ acts as
$\sqrt{1-\lambda}\,a^\dagger$. Since $e$ commutes with
$a^\dagger$, applying the transformed creation operator
$j$ times is equivalent on this vector to applying
$(\sqrt\lambda\,a^\dagger)^j$. Division by $\sqrt{j!}$
and a partial trace give
\begin{subequations}\label{eq:gain-matrix}
\begin{align}
 \mathcal A_{e^s}(E_{jl})
 &=\sum_{m=0}^\infty a_{jm}(s)a_{lm}(s)\,E_{j+m,l+m},
 \label{eq:gain-evolution}\\
 a_{jm}(s)&=e^{-s(j+1)/2}(1-e^{-s})^{m/2}
     \sqrt{\binom{j+m}{m}} .
 \label{eq:gain-coefficient}
\end{align}
\end{subequations}

In both expansions the environment trace pairs equal values
of $m$. It is the products of amplitudes that we differentiate.
They contain the integer power $(1-e^{-s})^m$, so only
$m=0,1$ contribute to the first derivative at zero. The two
one-mode derivatives are
\begin{subequations}\label{eq:matrix-generators}
\begin{align}
 \left.\partial_s\LL_{e^{-s}}(E_{jl})\right|_0
 &=\sqrt{jl}\,E_{j-1,l-1}-\tfrac{j+l}{2}E_{jl},
 \label{eq:loss-generator}\\
 \left.\partial_s\mathcal A_{e^s}(E_{jl})\right|_0
 &=\begin{aligned}[t]
 &\sqrt{(j+1)(l+1)}\,E_{j+1,l+1}\\[-2pt]
 &\quad-\tfrac{j+l+2}{2}E_{jl}.
 \end{aligned}
 \label{eq:gain-generator}
\end{align}
\end{subequations}
A term with a negative index is zero. Pairing these formulas
with $X$ and summing the one-mode generators over the tensor
factors yields Eq.~\eqref{eq:heisenberg-generator}.

To justify differentiation on the whole gain segment, set
$w_m=a_{jm}a_{lm}$ and $q_G=1-1/G<1$. For fixed $j,l$ the
binomial factors grow at most polynomially. Differentiating
the product in Eq.~\eqref{eq:gain-coefficient} gives, uniformly
on $0\le s\le\ln G$ and for $m\ge1$,
\begin{equation}\label{eq:gain-dominating}
 |w_m|+|\dot w_m|
 \le C_{jlG}(1+m)^{(j+l)/2+1}q_G^{m-1}.
\end{equation}
Thus the series and its derivative converge in trace norm
even after multiplication by any polynomial in the photon
number on either side. In fact, with $w_{-1}=0$,
\begin{equation}\label{eq:gain-recurrence}
 \dot w_m=\sqrt{(j+m)(l+m)}\,w_{m-1}
 -\big(m+1+\tfrac{j+l}{2}\big)w_m .
\end{equation}
This is exactly the coefficient obtained by applying
Eq.~\eqref{eq:gain-generator} term by term to the evolved
operator. For loss the analogous calculation involves a
finite sum. Tensor products of these expansions show that,
for any finite Fock vector $u$ and
$\rho_s=\Phi_s(\op u)$, one has
$\dot\rho_s=\mathcal G_*(\rho_s)$ in trace norm, where
$\mathcal G_*$ is the predual generator. The weighted
convergence also justifies moving the creation and
annihilation operators within the trace.

\hd{A common invariant domain.}
Let $R=\I+\sum_{j=1}^k\NN_j$ and use the dense space
$\mathcal D_\infty=\bigcap_{r\ge0}\operatorname{Dom}(R^r)$.
It is invariant under the creation and annihilation operators.
We show that it is also invariant under $M_s$ and $Y_s$.
This is useful because a coherent-state integral can take a
finite Fock vector to one with infinite Fock support.

Recall $h=d+\phi$ with $\phi$ smooth and compactly supported.
For every $p$ along the path, $h^p-d^p$ has the same compact
support bound. The Gaussian convolution in $P_c$ and
$0<b\le c\le b/a<1$ imply that $H_{s,p}-d^p$ and all its
spatial derivatives decrease faster than any inverse power
of $|x|$, uniformly along each segment. Indeed, after the
change of variables $u=cx+\sqrt{1-c^2}\,z$, the kernel on
this support is proportional to
$\exp[-|u-cx|^2/(1-c^2)]$. Its derivatives introduce only
polynomial factors with bounded coefficients. The same
estimate holds after differentiation in $s$ or $p$.
Since $H_{s,p}\ge m^p$, taking the $p$th root and rescaling
the coordinate preserve these estimates. In particular,
$\gamma_s(z)=\beta_{s,p(s)}(z/\sqrt S)-d$ and its time
derivative are uniformly Schwartz on each closed segment.

Put $K_s=M_s-d\I$. For nonnegative integers $r,u$, the
rank-one integral in Eq.~\eqref{eq:toe-operator} gives
\begin{equation}\label{eq:weighted-toeplitz}
\begin{aligned}
 \|R^rK_sR^u\|_1
 &\le\int_{\C^k}|\gamma_s(z)|\,
     \|R^r\ket z\|\,\|R^u\ket z\|\,
          \frac{\dd^{2k}z}{\pi^k}.
\end{aligned}
\end{equation}
The squared vector norms are moments of one plus a Poisson
variable of mean $|z|^2$, hence polynomials in $|z|^2$.
The integral is finite and the same bound with
$\dot\gamma_s$ justifies differentiating $K_s$ in trace norm.
The inverse is norm differentiable because
$M_s\ge m\I$. Using $Y_s M_s=M_sY_s=\I$ twice yields
\begin{equation}\label{eq:inverse-regularity}
 Y_s-d^{-1}\I=-d^{-2}K_s+d^{-2}K_sY_sK_s .
\end{equation}
The right side has the same weighted bounds, since $Y_s$
is bounded and the two outer factors $K_s$ absorb the
powers of $R$. This proves the asserted invariance. The
scalar parts vanish in commutators and in the generator,
so the corresponding expressions for $M_s$ and $Y_s$ extend
from $\mathcal D_\infty$ to bounded operators.

\subsection{Differentiating the inverse}

Write $\mathcal B=\partial_s+\mathcal G$ and suppress the
time argument. The ordinary derivative obeys the product
rule, while the generator has an extra term. Expanding
Eq.~\eqref{eq:heisenberg-generator} gives
\begin{equation}\label{eq:generator-product}
\begin{aligned}
 \mathcal B(XZ)&=(\mathcal B X)Z+X(\mathcal B Z)\\
 &\quad+\sum_j[J_j^\dagger,X][Z,J_j] .
\end{aligned}
\end{equation}
For example, the $j$th correction is the product of
$J_j^\dagger X-XJ_j^\dagger$ and $ZJ_j-J_jZ$.
Apply this rule to $MY=\I$. Since
$[Y,J_j]=Y[J_j,M]Y$, multiplication on the left by $Y$
and rearrangement give
\begin{equation}\label{eq:invder}
 \mathcal B Y
 =Y\left[-\mathcal B M+
     \sum_j[M,J_j^\dagger]Y[J_j,M]\right]Y .
\end{equation}
Since $[M,J_j^\dagger]=[J_j,M]^\dagger$ and $Y>0$, the sum
over the modes is positive semidefinite. To prove
$\mathcal B Y\le0$ it suffices to bound this sum by
$\mathcal B M$.

To evaluate the commutators, set $\Pi_z=\op z$.
Differentiating the normalized coherent-state expansion
in the Fock basis gives
\begin{equation}\label{eq:projector-derivatives}
 [a_j,\Pi_z]=-\partial_{\bar z_j}\Pi_z,~~
 [a_j^\dagger,\Pi_z]=\partial_{z_j}\Pi_z .
\end{equation}
For instance,
$\partial_{\bar z_j}\Pi_z=\Pi_z a_j-z_j\Pi_z$
and $a_j\Pi_z=z_j\Pi_z$. The constant part of the symbol
gives $d\I$ and drops out. Integrating the remaining
rapidly decreasing part by parts in
Eq.~\eqref{eq:toe-operator} gives
\begin{subequations}\label{eq:commutators}
\begin{align}
 [a_j,M]&=S^{-1/2}\mathcal T_S(\bar\partial_j\beta),
 \label{eq:annihilation-commutator}\\
 [a_j^\dagger,M]&=-S^{-1/2}\mathcal T_S(\partial_j\beta).
 \label{eq:creation-commutator}
\end{align}
\end{subequations}
Each factor $S^{-1/2}$ comes from the argument $z/\sqrt S$.
The two derivatives have equal modulus because $\beta$ is
real. Apply Eq.~\eqref{eq:symbol} with
$\mathcal T=\mathcal T_S$ and the appropriate derivative
as $f$. Summing over $j$ and using
Eq.~\eqref{eq:positive-drift} yields
\begin{equation}\label{eq:op}
\begin{aligned}
 \sum_j[M,J_j^\dagger]Y[J_j,M]
 &\le S^{-1}\mathcal T_S(|\bar\partial\beta|^2/\beta)\\
 &\le\mathcal B M .
\end{aligned}
\end{equation}
The two terms in the bracket of Eq.~\eqref{eq:invder}
therefore sum to a nonpositive operator. In particular,
$\mathcal B Y\le0$ on each segment.

\subsection{Integration and the endpoint condition}

For a finite Fock vector $u$, use the trace-norm derivative
of $\rho_s=\Phi_s(\op u)$ and the norm derivative of $Y_s$
to obtain
\begin{equation}\label{eq:segment-order}
\begin{aligned}
 \frac{\dd}{\dd s}\bra u\Phi_s^*(Y_s)\ket u
 &=\Tr[\dot\rho_s Y_s]+\Tr[\rho_s\dot Y_s]\\
 &=\Tr[\rho_s(\partial_s+\mathcal G)Y_s]\le0.
\end{aligned}
\end{equation}
This scalar differentiation suffices. Integrating between
the two endpoints and using density of the finite Fock
vectors gives an order inequality for bounded operators.
On the loss and gain segments, respectively, we obtain
\begin{subequations}\label{eq:ordered-segments}
\begin{align}
 (\LL_\ell^{\otimes k})^*(M_\ell^{-1})&\le M_0^{-1},
 \label{eq:loss-order}\\
 (\mathcal A_G^{\otimes k})^*(M_f^{-1})&\le M_\ell^{-1}.
 \label{eq:gain-order}
\end{align}
\end{subequations}
Apply the positive map $(\LL_\ell^{\otimes k})^*$ to
Eq.~\eqref{eq:gain-order}, then use Eq.~\eqref{eq:loss-order}.
The adjoint of the cascade acts in the reverse order, so the
result is exactly Eq.~\eqref{eq:inverse}.

\hd{Final exponent.}
It remains to check that the exponent in $M_f$ lies in the
range required by the duality argument. On the loss segment,
Eqs.~\eqref{eq:smoothing-speed} and~\eqref{eq:exponent-ode}
give $(c^2)'=c^2/S$ and $p'/p=(c^2)'/(1-c^2)$. Hence
$p(1-c^2)$ is constant and the exponent at the junction is
\begin{equation}\label{eq:loss-p}
 p_\ell=\frac{1-b^2}{1-b^2/a^2}.
\end{equation}
On the gain segment $c=b/a$ is constant and
$p'=b^2 e^{-s}/[(a^2-b^2)S_\ell]$. Integrating from
$0$ to $\ln G$ gives
\begin{equation}\label{eq:pf}
\begin{aligned}
 p_f&=\frac{1-b^2}{1-b^2/a^2}
 +\frac{b^2}{a^2-b^2}\frac{1-1/G}{S_\ell}\\
 &=\frac{1-b^2+b^2v/[\tau(N+1)]}{1-b^2/a^2}.
\end{aligned}
\end{equation}
The second equality uses $a^2 S_\ell=\ell S_0$ and
$G-1=v$. Since $b<a$, the denominator is strictly positive.
Clearing it gives
\begin{equation}\label{eq:final-p-test}
\begin{aligned}
 p_f\le2
 &\iff b^2\left(\frac{2}{a^2}-1+
             \frac{v}{\tau S_0}\right)\le1\\
 &\iff b^2(\tau N+2-\tau+3v)\le\tau(N+1),
\end{aligned}
\end{equation}
where the last line uses $2S_f-\tau S_0+v=\tau N+2-\tau+3v$.
This is Eq.~\eqref{eq:btest}. Equality gives $p_f=2$, which is
allowed in Eq.~\eqref{eq:dual-jensen}. The construction used
a joint test on $\C^k$ throughout, with the same exponent
for every $k$. This completes the proof of
Lemma~\ref{lem:comparison}.\hfill$\square$

\section{Relative entropy by complex interpolation}\label{ap:transfer}
We now convert the quadratic estimates into an entropy inequality
at the same block length. The key observation is that a quadratic
function of a marginal is a fourth power of a norm of a purification.
The projection onto the isometry range is linear on the purification.

\subsection{The receiver measurement}
\lemma{Weighted measurement bound}{lem:measurement}
Let $M$ be a positive operator-valued measure with total mass $\I$,
and let $S$ be a faithful density operator. Write
$\mu_S(\dd z)=\Tr[S M(\dd z)]$. For $T\ge0$ of finite trace,
the density $p=\dd\Tr[T M]/\dd\mu_S$ satisfies
\begin{equation}\label{eq:measure}
 \int p^2\,\dd\mu_S\le\qf(T\Vert S).
\end{equation}

\hd{Proof.}
Faithfulness gives absolute continuity. For a bounded real test $h$,
put $A_h=\int h\,\dd M$. Integrating
$(h\I-A_h)M(\dd z)(h\I-A_h)$ yields $A_h^2\le A_{h^2}$.
In an eigenbasis of $S$ with eigenvalues $s_i$,
\begin{equation}\label{eq:weighted-sum}
\begin{aligned}
 \|S^{1/4}A_h S^{1/4}\|_2^2
 &=\sum_{ij}\sqrt{s_i s_j}\,|(A_h)_{ij}|^2\\
 &\le\Tr[S A_h^2]\le\int h^2\,\dd\mu_S ,
\end{aligned}
\end{equation}
by $2\sqrt{s_i s_j}\le s_i+s_j$. Pair this operator with
$S^{-1/4}TS^{-1/4}$ in the Hilbert--Schmidt inner product.
Cauchy--Schwarz bounds $|\int hp\,\dd\mu_S|$ by
$\|h\|_2\sqrt{\qf(T\Vert S)}$. Taking the supremum over these
tests proves the claim whenever the right side is finite. The
other case is immediate.\hfill$\square$

\subsection{An entropy inequality at fixed block length}
In this subsection $B,E$ denote entire output blocks. For a positive
contraction $S$ with zero kernel, use the notation
\begin{equation}\label{eq:relative-contraction}
 D(\beta\Vert S)=\Tr\beta(\log_2\beta-\log_2 S).
\end{equation}
This expression is useful even for $S=\I$, when it equals
$-S(\beta)$ with $S(\beta)$ denoting entropy. All negative powers below act on the indicated supports.
For a weight whose inverse is unbounded, the weighted squared
norm is the increasing limit obtained by restricting the weight
to its spectral subspace $[1/m,1]$ and sending $m\to\infty$.

\lemma{Interpolation on purifications}{lem:transfer}
Let $P$ be an orthogonal projection on $B\otimes E$ and
$S_B,S_E$ be positive contractions with zero kernel. Suppose
for some $K>0$ and every positive trace-class $\omega$ that
\begin{equation}\label{eq:four}
 \qf\big(\Tr_B[P\omega P]\Vert S_E\big)
 \le K\,\qf(\omega_B\Vert S_B).
\end{equation}
It suffices to assume this when the right side is finite.
For a state $\rho=P\rho P$, put $\beta=\rho_B$, $\gamma=\rho_E$.
Assume
\begin{subequations}\label{eq:mom}
\begin{align}
 &\Tr\sqrt\beta+\Tr\sqrt\gamma<\infty, \label{eq:roots}\\
 &\Tr[\beta(\ln S_B)^2]<\infty,~~
   \Tr[\gamma|\ln S_E|]<\infty . \label{eq:log-moments}
\end{align}
\end{subequations}
Then
\begin{equation}\label{eq:transfer}
 D(\gamma\Vert S_E)\le D(\beta\Vert S_B)+\log_2 K .
\end{equation}

\hd{Proof.}
Fix an auxiliary system $R$ large enough to purify $\rho$. In product bases a vector
$\psi$ on $BER$ defines a matrix $X$ by
$X_{b,(e,r)}=\psi_{ber}$. Apply $P\otimes\I_R$ to the vector
and rearrange its coefficients as
\begin{equation}\label{eq:reshuffle}
 (\mathcal V X)_{e,(b,r)}=[(P\otimes\I_R)\psi]_{ber}.
\end{equation}
This is a complex-linear Hilbert--Schmidt contraction, since
rearrangement preserves the sum of squared moduli. For
$\omega=\Tr_R\op\psi$,
\begin{subequations}\label{eq:marginals}
\begin{align}
 XX^\dagger&=\omega_B, \label{eq:marginal-B}\\
 (\mathcal V X)(\mathcal V X)^\dagger&=\Tr_B[P\omega P]. \label{eq:marginal-E}
\end{align}
\end{subequations}
Here and below $\|\cdot\|_p$ denotes a Schatten norm on matrices.
For any Hilbert--Schmidt matrix $A$ one has
\begin{equation}\label{eq:purified-norm}
 \|S^{-1/4}A\|_4^4=\qf(AA^\dagger\Vert S).
\end{equation}
For clarity, insert $Q_m=\mathbf1_{[1/m,1]}(S)$ to the left
of $S^{-1/4}A$. For this bounded weight the identity follows
by squaring the weighted marginal and taking its trace.
If the right side is finite, the cutoffs are Cauchy in
Schatten~$4$. Indeed the fourth power of the norm of a
difference is the squared Hilbert--Schmidt norm of the
corresponding diagonal block of the weighted marginal, which
vanishes in the tail. The limit is $S^{-1/4}A$ by closedness
of $S^{-1/4}$ on each vector. Thus Eq.~\eqref{eq:four} gives
\begin{equation}\label{eq:fouramp}
 \|S_E^{-1/4}\mathcal V A\|_4
 \le K^{1/4}\|S_B^{-1/4}A\|_4 .
\end{equation}

Choose $\psi$ to purify $\rho$ and set $Y=\mathcal V X$. Since
$\|(P\otimes\I_R)\psi\|^2=\Tr[P\rho]=1$, we have
\begin{equation}\label{eq:fixedamp}
 XX^\dagger=\beta,\quad YY^\dagger=\gamma,\quad
 \mathcal V^*Y=X .
\end{equation}
The adjoint here is for the Hilbert--Schmidt inner product.
Indeed $\mathcal V^*\mathcal V$ acts as $P\otimes\I_R$
in the first arrangement. Use the polar decompositions
$X=\sqrt\beta\,U$ and $Y=\sqrt\gamma\,W$.

\hd{A scalar function on the strip.}
Put $R_\varepsilon=S_E+\varepsilon\I$, $0<\varepsilon\le1$.
Equation~\eqref{eq:fouramp} still holds with $R_\varepsilon$ in
place of $S_E$, because $R_\varepsilon^{-1/4}S_E^{1/4}$ is
contractive. For $0\le\Re z\le1$ set
\begin{subequations}\label{eq:strip}
\begin{align}
 A(z)&=S_B^{z/4}\beta^{1/2-z/4}U, \label{eq:strip-input}\\
 L(z)&=W^\dagger\gamma^{1/2+z/4}R_\varepsilon^{-z/4}, \label{eq:strip-dual}\\
 F(z)&=\Tr[L(z)\,\mathcal V A(z)] . \label{eq:strip-pairing}
\end{align}
\end{subequations}
Powers of states vanish on their kernels. The factors $A,L$
are bounded in Hilbert--Schmidt norm throughout the strip.
Indeed the squares of the singular values of the state powers
are bounded by the corresponding eigenvalues of $\sqrt\beta$
and $\gamma$, respectively. The other factors are bounded
uniformly for fixed $\varepsilon$. Spectral series then give
continuity on the closed strip and analyticity in its interior,
by finite-rank approximation of the state powers and the spectral
calculus for the weights. Thus $F$ is bounded, continuous on the
strip, and analytic inside.

On the line $z=it$, both Hilbert--Schmidt norms equal one.
Cauchy--Schwarz gives $|F(it)|\le1$. On the other line,
$z=1+it$, unitary imaginary powers and the two polar
decompositions give
\begin{equation}\label{eq:strip-norms}
 \|S_B^{-1/4}A(z)\|_4=1,~~
 \|L(z)R_\varepsilon^{1/4}\|_{4/3}=1 .
\end{equation}
For example the nonzero singular values of the second factor
are the $3/4$ powers of the nonzero eigenvalues of $\gamma$.
Inserting $R_\varepsilon^{1/4}R_\varepsilon^{-1/4}$ in the trace,
Schatten H\"older and Eq.~\eqref{eq:fouramp} give
$|F(1+it)|\le K^{1/4}$. Consequently
\begin{equation}\label{eq:lines}
 |F(s)|\le K^{s/4}\quad(0\le s\le1),~~ F(0)=1 .
\end{equation}
For the bound, apply the maximum modulus principle on expanding
rectangles to $F(z)K^{-z/4}\exp[\alpha(z^2-1)]$ for $\alpha>0$.
The horizontal sides tend uniformly to zero. Let $\alpha\downarrow0$.
The equality follows from $A(0)=X$ and $L(0)=Y^\dagger$.

\hd{Derivative at the equality point.}
The right derivatives of $A,L$ exist in Hilbert--Schmidt norm.
For the state powers, the squared difference quotients near zero
are dominated in their eigenbases by a constant times
$\lambda^{1/2}$, since $\lambda^{3/4}|\ln\lambda|^2=O(\sqrt\lambda)$
for $0<\lambda\le1$. For $S_B^{s/4}X$, use
$|(a^{s/4}-1)/s|\le|\ln a|/4$ for $0<a\le1$ and
Eq.~\eqref{eq:mom}. The regularized logarithm is bounded.
The product rule follows by strong continuity of the uniformly
bounded weight powers acting on Hilbert--Schmidt operators.
From Eq.~\eqref{eq:fixedamp},
\begin{subequations}\label{eq:derivatives}
\begin{gather}
 \begin{aligned}
   4\Tr[Y^\dagger\mathcal V A'(0)]
 &=4\Tr[X^\dagger A'(0)]\\
   &=\Tr\beta(\ln S_B-\ln\beta),
 \end{aligned} \label{eq:strip-derivative-B}\\
 4\Tr[L'(0)Y]=\Tr\gamma(\ln\gamma-\ln R_\varepsilon). \label{eq:strip-derivative-E}
\end{gather}
\end{subequations}
Adding the two identities yields a real derivative.
Equation~\eqref{eq:lines} implies $4\Re F'(0)\le\ln K$.
Let $\varepsilon\downarrow0$ by monotone convergence applied to
$(\ln 2)\I-\ln R_\varepsilon$ and divide by $\ln 2$. This proves
Eq.~\eqref{eq:transfer}.\hfill$\square$

\subsection{Application to the Gaussian channel}\label{sec:transfer-gaussian}
Take $V_n=V^{\otimes n}$, $P=V_n V_n^\dagger$,
$S_B=\sigma_B^{\otimes n}$ and $S_E=\sigma_E^{\otimes n}$.
For $\omega$ of finite joint Fock support, $T=V_n^\dagger\omega V_n$
has finite Fock support as well. The vacuum cascade obeys
$n_A=n_B+n_{\rm loss}-n_{\rm gain}$ on each nonzero Fock matrix
element. Also
$\Tr_B[P\omega P]=\Ec^{\otimes n}(T)$. When Eq.~\eqref{eq:btest}
holds for the value in Eq.~\eqref{eq:b}, Lemmas~\ref{lem:env}
and~\ref{lem:comparison} give
\begin{equation}\label{eq:sm}
 \qf(\Tr_B[P\omega P]\Vert S_E)
 \le\|p_{\omega_B,S_f}\|_2^2
 \le\qf(\omega_B\Vert S_B).
\end{equation}
The last step applies Lemma~\ref{lem:measurement} to the scaled
heterodyne measurement, whose law on $S_B$ is $\mu$.

To extend this to arbitrary $\omega$, compress it by
$P_m^B\otimes P_m^E$, the two finite total-photon cutoffs. The
new receiver marginal is bounded above by $P_m^B\omega_B P_m^B$.
Since $P_m^B$ commutes with $S_B$, the rightmost quantity in
Eq.~\eqref{eq:sm} cannot increase. Here we used monotonicity of
the Hilbert--Schmidt norm in positive order and contractivity
under compression. On the left the unweighted marginal converges
in trace norm. In an eigenbasis of $S_E$, the weighted squared norm
is a sum of nonnegative squared matrix elements with fixed weights.
Fatou's lemma therefore gives Eq.~\eqref{eq:four} with $K=1$.

Finally, for a finite Fock input $\rho$ there is a finite $c$
with $\rho\le c\,\theta_N^{\otimes n}$. Its two output marginals
are dominated by $cS_B$ and $cS_E$. The thermal spectra have
summable square roots and finite logarithmic second moments.
Eigenvalue monotonicity and the preceding domination imply
Eq.~\eqref{eq:mom}. Applying Lemma~\ref{lem:transfer} to
$V_n\rho V_n^\dagger$ proves Eq.~\eqref{eq:relative}.

For a general finite-mean input use normalized total-photon
truncations. They converge in trace norm and in mean total number.
The output energies stay bounded by the linear dilation, so the
output entropies converge by energy-constrained continuity
\cite{Winter}. The affine cross-entropy terms of
Lemma~\ref{lem:tangent} converge as well. This proves the
comparison on the entire finite-energy domain.

\section{The low-noise condition and the three curves}\label{ap:condition}
The remaining scalar calculation relates the state-dependent correlation
in Lemma~\ref{lem:env} to the bound in Lemma~\ref{lem:comparison}.
Write $\alpha=\operatorname{arsinh}\sqrt u$ and
$\gamma=\operatorname{arsinh}\sqrt w$. From \eqref{eq:ident},
\begin{subequations}\label{eq:squeeze-parameters}
\begin{align}
 d&=\sinh(\alpha+\gamma)=\sqrt{\delta N}+\sqrt{v(N+1)}, \label{eq:squeeze-sinh}\\
 h&=\cosh(\alpha+\gamma)=\sqrt{\tau+Nz_N^2}. \label{eq:squeeze-cosh}
\end{align}
\end{subequations}
The last identity follows by expanding $1+d^2$. Since
$\Delta=\cosh(\alpha+\gamma)\cosh(\alpha-\gamma)$,
\eqref{eq:b} becomes
\begin{subequations}\label{eq:simplify}
\begin{gather}
 \begin{aligned}
   C&=\tfrac12\left[(N+y+1)d/h+h\sinh(\alpha-\gamma)\right]\\
   &=\frac{(N+1)\sqrt{\delta N}+N\sqrt{v(N+1)}}h,
 \end{aligned} \label{eq:correlation-C}\\
 b^4=\frac{(N+1)z_N^2}{\tau+Nz_N^2}. \label{eq:correlation-b}
\end{gather}
\end{subequations}
For the second equality use
$\sinh(\alpha-\gamma)=\sqrt{\delta N}-\sqrt{v(N+1)}$ and
$d\sinh(\alpha-\gamma)=N-y$. Both sides of \eqref{eq:btest} are positive,
so squaring it and multiplying by the denominators yields
\begin{equation}\label{eq:scalar-test}
 z_N^2\big[(\tau N+A)^2-\tau^2N(N+1)\big]\le\tau^3(N+1).
\end{equation}
This is precisely Eq.~\eqref{eq:test}, which guarantees $0<b<a<1$.
Thus the comparison in Eq.~\eqref{eq:relative} holds throughout the
stated region.

\hd{Completion of the proof of Theorem~1.}
A number state of occupation $j$ gives a pure joint output and
hence zero coherent information. Equations~\eqref{eq:relative}
and~\eqref{eq:tangent} give $0\le J(N)+J'(N)(j-N)$ for every
$j$. Letting $j$ grow shows that $J'(N)\ge0$.
For every block with $T_\rho\le nN$ the same equations imply
\begin{equation}\label{eq:affine-converse}
 \Ic(\rho,\E\ot n)\le nJ(N)+J'(N)(T_\rho-nN)\le nJ(N).
\end{equation}
The thermal product attains equality. The number operator is a
Gibbs observable and the thermal maximum bounds the output
entropy. The energy-constrained coding theorem
\cite[Theorem~5]{WQ} therefore gives Eq.~\eqref{eq:main}.\hfill$\square$

\hd{Dependence on the energy.}
The bracket in \eqref{eq:test} can be written as
\begin{equation}\label{eq:test-bracket}
 A^2-(A-\tau)^2\frac{N}{N+1}
 =\tau[1+3(\delta+v)]+\frac{(A-\tau)^2}{N+1}.
\end{equation}
Both this expression and $z_N^2$ are positive and strictly decreasing in $N$,
since $\delta,v>0$. Thus $B_N$ decreases from infinity to \eqref{eq:limit}.
For $B_\infty<1$ there is exactly one root $N_*$, whereas for $B_\infty\ge1$
no finite energy passes this test.

\hd{Construction of Fig.~\ref{fig:regions}.}
For a fixed input energy write $r_N=\sqrt{1+1/N}$. Introduce $t,d_0$ and $\chi_N$
for the three families as follows.
\begin{equation}\label{eq:boundary-parameters}
 \begin{array}{@{}lccc@{}}
\toprule
\text{Channel}&t&d_0&\chi_N\\
\midrule
\LL_{\eta,\nu} &(1-\eta)/\eta&2+3\nu&
  (\sqrt{\nu}+r_N\sqrt{1+\nu})^2\\[2pt]
\mathcal A_{\kappa,\nu} &(\kappa-1)/\kappa&1+3\nu&
  (\sqrt{1+\nu}+r_N\sqrt{\nu})^2\\[2pt]
\mathcal Z_\xi &\xi&3&(1+r_N)^2\\
\bottomrule
\end{array}
\end{equation}
Substitution gives $z_N^2=\tau \chi_N t$ and $A=\tau(1+d_0 t)$. Hence the boundary
is the unique positive solution of
\begin{equation}\label{eq:cubic}
 \chi_N t\left(1+2d_0 t+\frac{d_0^2 t^2}{N+1}\right)=1.
\end{equation}
The left side is strictly increasing for $t\ge0$ and exceeds one at $t=1$.
If $t_*$ is its root, the three conditions are respectively
$\eta\ge1/(1+t_*)$, $\kappa\le1/(1-t_*)$ and $\xi\le t_*$.
We evaluated the cubic at 161 logarithmically spaced energies from $0.01$ to
$100$ photons per use. For each marked channel in Fig.~\ref{fig:regions},
we solve $B_{N_*}=1$ for the input budget $N_*$.
The noiseless edges are understood as limits.

\section{Energy bounds and unconstrained capacities}\label{ap:energy}
\hd{Proof of Corollary~\ref{cor:tangent}.}
For $B_\infty<1$ the threshold $N_*>0$ satisfies $B_{N_*}=1$.
Fix $0\le N\le N_*$. For the lower bound, use $\theta_{N_*}$
on $m=\lfloor nN/N_*\rfloor$ modes and the vacuum on the
remaining $n-m$. The total mean photon number is $mN_*\le nN$.
Coherent information adds on this product input, and the
vacuum contributes zero. Dividing by $n$ and taking the coding
limit \cite[Theorem~5]{WQ} gives
\begin{equation}\label{eq:sharing}
 Q(\E,N)\ge\lim_{n\to\infty}\frac{m}{n}J(N_*)
 =\frac{N}{N_*}J(N_*).
\end{equation}
For thermal loss, this rate also follows from the correlated
thermal construction of Ref.~\cite{NPJ}. The total energy
constraint here permits time sharing directly.

For the upper bound, fix the thermal reference at $N_*$. For
any input with $T_\rho\le nN$, Eqs.~\eqref{eq:relative}
and~\eqref{eq:tangent}, together with $J'(N_*)\ge0$, give
\begin{equation}\label{eq:threshold-tangent}
\begin{aligned}
 \frac{1}{n}\Ic(\rho,\E\ot n)
 &\le J(N_*)+J'(N_*)\left(\frac{T_\rho}{n}-N_*\right)\\
 &\le J(N_*)+J'(N_*)(N-N_*).
\end{aligned}
\end{equation}
Regularization \cite[Theorem~5]{WQ} gives the upper bound in
Eq.~\eqref{eq:below} for $N>0$. At $N=0$ the only input is the
vacuum, so $Q(\E,0)=0$ and the same inequalities hold.
At $N=N_*$ both bounds equal $J(N_*)$ by Theorem~1.\hfill$\square$

\hd{Thermal-loss example.}
To evaluate the slope, differentiate Eq.~\eqref{eq:occup}
with respect to the mean input photon number,
\begin{subequations}\label{eq:slope}
\begin{align}
 \Delta'&=\big[(N+y+1)(1+\tau)-2\tau(2N+1)\big]/\Delta, \label{eq:derivative-discriminant}\\
 u'&=(\Delta'+1-\tau)/2, \label{eq:derivative-occup}\\
 w'&=(\Delta'-1+\tau)/2, \label{eq:derivative-w}\\
 J'(N)&=\tau g'(y)-u'g'(u)-w'g'(w), \label{eq:derivative-J}\\
 g'(t)&=\log_2(1+1/t). \label{eq:derivative-g}
\end{align}
\end{subequations}
For $\LL_{0.9,0.1}$ we find $N_*\simeq0.338$. At $N=1/4$,
time sharing gives $\simeq0.528$ qubits per use, while the
thermal input achieves $J(N)\simeq0.591$. With $\ell=0.9/1.01$,
the gaps above the latter rate are
\begin{subequations}\label{eq:gap-example}
\begin{align}
 J(N_*)+J'(N_*)(N-N_*)-J(N)&\simeq0.0104, \label{eq:gap-tangent}\\
 g(\ell N)-g((1-\ell)N)-J(N)&\simeq0.0651. \label{eq:gap-processing}
\end{align}
\end{subequations}
The first line uses the unrounded threshold in Eq.~\eqref{eq:below}.
The second uses the data-processing bound \cite{SWAT}.
The second gap is about $6.3$ times the first.

\hd{Small budgets.}
For $v,\delta>0$, Eq.~\eqref{eq:occup} gives $u(0)=0$ and
$w(0)=v$. Smoothness at zero and Eq.~\eqref{eq:ident} yield
$u(N)=\delta N/(1+v)+O(N^2)$. Since $g(y)-g(w)=O(N)$
and $g(u)=u\log_2(1/u)+O(u)$, we obtain
\begin{equation}\label{eq:small-energy}
 J(N)=-\frac{\delta}{1+v}\,N\log_2(1/N)+O(N)
 \quad(N\downarrow0).
\end{equation}
Thus $J(N)<0\le Q(\E,N)$ for sufficiently small positive $N$.
More generally, time sharing at any $M>N$ with $J(M)>0$
gives $Q(\E,N)\ge(N/M)J(M)>0$.

\subsection{Proof of Corollary~\ref{cor:unconstrained}}
\hd{Removing the photon budget.}
For each channel in Eq.~\eqref{eq:families}, write $C_n(N)$ for
Eq.~\eqref{eq:block} restricted to $T_\rho\le nN$. Then
$C_n=\sup_{N\ge0} C_n(N)$ and
\begin{equation}\label{eq:remove}
 Q(\E)=\lim_{N\to\infty}Q(\E,N)=\sup_{n\ge1} C_n .
\end{equation}
The capacity $Q(\E,N)$ is nondecreasing in $N$.
By the energy-constrained coding theorem \cite[Theorem~5]{WQ},
$Q(\E,N)=\sup_{n\ge1}C_n(N)$. The two suprema commute, so
$\lim_N Q(\E,N)=\sup_n C_n\le Q(\E)$.

For the converse, take an unrestricted entanglement transmission
code of rank $K$ on $n$ uses. Project the encoded state onto inputs with
at most $m$ photons in total and normalize. As $m\to\infty$,
the joint state of the reference and input converges in trace
norm to the original state. Since the decoded overlap with the pure target is
affine, some pure component attains at least the average overlap.
Its input marginal $\rho$ has finite energy.

Let $R_0$ be the reference, $D$ the decoded system, and $\epsilon$
the final trace distance from the target for that component.
By data processing and conditional entropy continuity on the
finite reference \cite{Winter},
\begin{equation}\label{eq:codebound}
\begin{aligned}
 nC_n&\ge\Ic(\rho,\E^{\otimes n})\ge-S(R_0|D)\\
 &\ge (1-2\epsilon)\log_2 K
 -(1+\epsilon)h_2\!\left(\frac{\epsilon}{1+\epsilon}\right),
\end{aligned}
\end{equation}
where $h_2$ is binary entropy. Let the truncation error vanish
along a reliable sequence. Then $\epsilon\to0$, giving
$Q(\E)\le\sup_n C_n$ and proving Eq.~\eqref{eq:remove}.

\hd{Application of Theorem~1.}
For positive excess noise and $B_\infty<1$, Eq.~\eqref{eq:test}
holds for every $N\ge N_*$, independently of $n$. Hence
\begin{equation}\label{eq:large-budget}
 C_n(N)=Q(\E,N)=J(N)~~(N\ge N_*,\ n\ge1).
\end{equation}
At each fixed $n$, let $N$ tend to infinity. The nested energy
constraints and Eq.~\eqref{eq:remove} now give
$C_n=Q(\E)=\lim_N J(N)$. In particular, the thermal products
approach the unrestricted block supremum at every block length.

\hd{Channel parameters.}
Substituting Eq.~\eqref{eq:families} into Eq.~\eqref{eq:limit} gives
\begin{equation}\label{eq:inftest}
 B_\infty=
 \begin{cases}
 (x+6\nu+4)/(c_\nu x^2) &\text{for }\LL_{\eta,\nu},\\
 [d+(6\nu+2)d^2]/c_\nu&\text{for }\mathcal A_{\kappa,\nu},\\
 4\xi(1+6\xi)&\text{for }\mathcal Z_\xi .
 \end{cases}
\end{equation}
Here $(\sqrt{1+\nu}+\sqrt\nu)^2=1/c_\nu$. Solving
$B_\infty\le1$ in each row gives the conditions in
Corollary~\ref{cor:unconstrained}(a)--(c), including the positive
root $x_0$ in Eq.~\eqref{eq:eta0}.

\hd{Limits of the thermal rate.}
The identities in Eq.~\eqref{eq:ident} and $u-w=N-y$ give
\begin{equation}\label{eq:occupationlimits}
 \begin{array}{c|cc}
 &u&w\\\hline
 \LL_{\eta,\nu}& (1-\eta)N+O(1)&\nu+o(1)\\
 \mathcal A_{\kappa,\nu}&\nu+o(1)&(\kappa-1)N+O(1)\\
 \mathcal Z_\xi&\sqrt{\xi N}+O(1)&\sqrt{\xi N}+O(1).
\end{array}
\end{equation}
For attenuation, $u\ge N-y$ implies $w=O(1)$ and hence
$w=v(N+1)/(1+u)\to\nu$. The amplifier calculation interchanges
$u,w$ and uses $u=\delta N/(1+w)$. For additive noise,
$w-u=\xi$ and $u(1+\xi+u)=\xi N$. Substitution into
Eq.~\eqref{eq:main}, using $g(t)=\log_2(et)+o(1)$ at large $t$,
yields respectively
\begin{equation}\label{eq:Jlimits}
 \lim_{N\to\infty}J(N)=
 \begin{cases}
 \log_2 x-g(\nu)&\text{for }\LL_{\eta,\nu},\\
 -\log_2 d-g(\nu)&\text{for }\mathcal A_{\kappa,\nu},\\
 -\log_2(e\,\xi)&\text{for }\mathcal Z_\xi .
 \end{cases}
\end{equation}
These are the rates in Eqs.~\eqref{eq:thermalQ}, \eqref{eq:ampQ}
and~\eqref{eq:add}, respectively. They remain achievable at
the endpoints by taking the input energy to infinity.

\hd{Vacuum bath.}
If $B_\infty<1$ at $\nu=0$, the strict inequality persists
for small $\nu>0$. For each finite-mean input block, the
common dilation with a purified bath gives trace-norm
convergence of both outputs as $\nu\downarrow0$. Their energies
remain bounded. Entropy continuity \cite{Winter} thus extends
the upper bound to each such input and hence to $C_n$.

\hd{Thresholds with $B_\infty=1$.}
For positive excess noise no finite budget passes the test. Compare
the threshold channel with one strictly inside the interval,
using the same bath population. The composition rules are
\begin{subequations}\label{eq:composition}
\begin{align}
 \LL_{\eta,\nu}
 &=\LL_{\eta/\eta',\nu}\circ\LL_{\eta',\nu}, &&\eta<\eta'<1, \label{eq:compose-loss}\\
 \mathcal A_{\kappa,\nu}
 &=\mathcal A_{\kappa/\kappa',\nu}\circ\mathcal A_{\kappa',\nu},
 &&1<\kappa'<\kappa, \label{eq:compose-amplifier}\\
 \mathcal Z_{\xi}
 &=\mathcal Z_{\xi-\xi'}\circ\mathcal Z_{\xi'},&&0<\xi'<\xi . \label{eq:compose-additive}
\end{align}
\end{subequations}
These identities follow by composing the Gaussian
transformations of first and second moments. Output processing cannot increase coherent information,
so at each $n$ the interior formula bounds $C_n$ from above.
Let $\eta'\downarrow\eta$, $\kappa'\uparrow\kappa$, or
$\xi'\uparrow\xi$, respectively. The resulting bounds coincide
with Eq.~\eqref{eq:Jlimits} at the endpoints. Equation~\eqref{eq:remove}
completes the proof without assuming continuity of the
capacity.\hfill$\square$

\section{One-way distillation and two-way reciprocity}\label{ap:oneway}
\hd{Proof of Corollary~\ref{cor:hash}.}
Let $\Omega=\Omega_N$ and write the input two-mode squeezed vacuum as
\begin{equation}\label{eq:probe}
 \ket{\psi_N}_{RA}=\sum_{j=0}^{\infty}\sqrt{\frac{N^j}{(1+N)^{j+1}}}
 \ket{j}_R\ket{j}_A .
\end{equation}
The marginal entropies of $\Omega$ are $g(N)$ and $g(y)$, while its joint
entropy is $g(u)+g(w)$ by Appendix~\ref{ap:environment}. Hashing in either
direction gives the respective entropy difference as an achievable rate
when it is positive \cite{DW,RCI}. For these finite-energy Gaussian probes,
the achievability argument follows by truncating the source and receiver
and then removing the cutoffs as in \cite[Appendix~E.3]{SP}.

\hd{Forward direction.}%
Collect all the sender's actions on $n$ copies
into a single instrument, and refine each outcome to its individual Kraus
operators. The receiver can defer all actions until the messages have arrived.
Since the instrument commutes with the channel on the other half, each
refined branch before transmission is a pure state with input marginal
$\rho_i$. The marginal averaged over outcomes is exactly $\theta_N\ot n$.
Equations~\eqref{eq:relative} and~\eqref{eq:tangent} imply
\begin{equation}\label{eq:ensemble-bound}
\begin{aligned}
 &\sum_i p_i\,\Ic(\rho_i,\E\ot n)\\
 &\quad\le nJ(N)+J'(N)\left(\Tr\theta_N\ot n\sum_j\NN_j-nN\right)\\
 &\quad=nJ(N).
\end{aligned}
\end{equation}
To bound the final coherent information, use data processing for receiver decoding. Forgetting branch information
cannot increase the average coherent information by convexity. The branch
energies are finite almost surely by their finite average. The same argument
uses integrals for general outcomes. One may also approximate instruments on
a finite input support and finite final registers. Conditional entropy
continuity on the finite target registers \cite{Winter} converts a vanishing-error output
with target Schmidt rank $d_n$ to at least $(1-o(1))\log_2d_n-o(1)$ coherent information.
This proves \eqref{eq:oneway}.

\hd{Reverse direction.}
The state with its two subsystems exchanged is
$(\id\otimes\E_{\tau',v'})(\op{\psi_y})$. Indeed its two means are $y,N$,
and $\tau'y(y+1)=\tau N(N+1)$ gives the same pair correlation.
Also $1+v'-\tau'=(N+1)v/y>0$. The forward result applied to this
representation gives $D_\leftarrow(\Omega_N)=Q(\E_{\tau',v'},N')$.
Its forward hashing rate is $S(R)-S(RB)=J_{\rm rev}(N)$,
which proves Eq.~\eqref{eq:otherway}. 

\hd{When the forward condition suffices.}
Suppose $N\ge y$ and the forward test holds. For this comparison put
$P=\tau N(N+1)$, $a=N(y+1)-P=N\delta$, and
$b=y(N+1)-P=(N+1)v$. Exchanging the two modes preserves $P$
and interchanges $(N,a)$ with $(y,b)$. Write $D_0=z_N^2/\tau$
and $r=(2\delta+v)/\tau$. Then
\begin{subequations}\label{eq:swapped-test}
\begin{align}
 B_N&=D_0[1+2r+r^2/(N+1)], \label{eq:expanded-B}\\
 \sqrt{P D_0}&=\sqrt N(\sqrt a+\sqrt b)+\sqrt{a/N}, \label{eq:expanded-D}\\
 Pr&=2(N+1)a+Nb . \label{eq:expanded-r}
\end{align}
\end{subequations}
Use primes for the exchanged description. Since
$1\ge B_N\ge D_0>v/\tau$, we have $P-Ny=N(\tau-v)>0$.
Consequently $a-b=N-y\ge0$ and
$ya-Nb=(N-y)(P-Ny)\ge0$. This proves $D_0\ge D'_0$.

To compare the other terms let $f(t)=2\sqrt{t+1}$ and
$h(t)=t/\sqrt{t+1}$. Both increase, with $f\ge h$. Hence
\begin{equation}\label{eq:r-comparison}
\begin{aligned}
 \frac{Pr}{\sqrt{N+1}}&=f(N)a+h(N)b\\
 &\ge f(y)a+h(y)b\\
 &\ge f(y)b+h(y)a=\frac{Pr'}{\sqrt{y+1}} .
\end{aligned}
\end{equation}
This also gives $r\ge r'$, proving $B_{y}(\tau',v')\le B_N(\tau,v)$.
For thermal loss $N\ge y$ is equivalent to $N\ge\nu$.

\hd{Advantage of classical communication.}
Under the forward test, $Q(\E,N)=g(y)-g(u)-g(w)$. Sending half of
$\ket{\psi_N}$ and allowing Bob to send classical messages to Alice gives
\begin{equation}\label{eq:reverse-lower}
 Q_2(\E,N)\ge D_\leftarrow(\Omega)\ge g(N)-g(u)-g(w).
\end{equation}
Subtracting proves the bound in \eqref{eq:gap}, even if the reverse test
fails. For thermal loss with $N>\nu$ the received mean $y$ is strictly
smaller than $N$, and $g$ is strictly increasing. This proves the strict
advantage. \hfill$\square$

\hd{Proof of two-way reciprocity.}
Write $\E^{\rm th}_{\tau,\nu}$ for $\LL_{\tau,\nu}$ if $0<\tau<1$
and $\mathcal A_{\tau,\nu}$ if $\tau>1$. Use quadratures
$\boldsymbol r=(q,p)^{\mathsf T}$ with $[q,p]=2i$ and vacuum
covariance $I_2$. The covariance action is
\begin{equation}\label{eq:thermal-action}
 V\longmapsto\tau V+\lambda_\tau I_2,~~
 \lambda_\tau=|1-\tau|(2\nu+1).
\end{equation}
In particular $\lambda_{1/\tau}=\lambda_\tau/\tau$.

\hd{A reverse simulation at finite energy.}
Alice prepares $\ket{\psi_M}_{RA}$ and transmits $A$ through
$\E^{\rm th}_{\tau,\nu}$ to Bob. Put $\mu=2M+1$,
$c=\sqrt{\mu^2-1}$, and $Z=\operatorname{diag}(1,-1)$.
The shared state $\Omega_M$ on $RB$ has covariance
\begin{equation}\label{eq:resource-covariance}
 \begin{pmatrix}
 \mu I_2 & \sqrt\tau\,c Z\\
 \sqrt\tau\,c Z & (\tau\mu+\lambda_\tau)I_2
 \end{pmatrix}.
\end{equation}
For reverse teleportation \cite{BK}, Bob measures the
commuting components of $\boldsymbol r_T-Z\boldsymbol r_B$ on
the input $T$ and his mode $B$. He sends the outcomes to Alice,
who displaces $R$ by these values scaled by $h=1/\sqrt\tau$.
The output characteristic function is
\begin{equation}\label{eq:characteristic}
 \chi_{\rm out}(z)=\chi_T(hz)
 \exp[-\gamma_M |z|^2/2],
\end{equation}
where $\chi_T(z)=\langle e^{i z^{\mathsf T}\boldsymbol r_T}\rangle$.
Indeed, averaging the displacement phase over the Bell
measurement gives the characteristic function of
$h\boldsymbol r_T+\boldsymbol r_R-hZ\boldsymbol r_B$.
The Gaussian resource contributes covariance $\gamma_M I_2$,
where~\cite[Eqs.~(52)--(54)]{LLSBP}
\begin{equation}\label{eq:sim-noise}
\begin{aligned}
 \gamma_M
 &=\mu+h^2(\tau\mu+\lambda_\tau)-2h\sqrt\tau\,c\\
 &=\lambda_{1/\tau}+2(\mu-c).
\end{aligned}
\end{equation}
Thus the simulated channel is $\E^{\rm th}_{1/\tau,\nu_M}$
with $\nu_M=\nu+(\mu-c)/|1-1/\tau|$, even for inputs
entangled with a memory.

\hd{Uniform error and adaptive protocols.}
The simulated and target channels use the same beam splitter
or two-mode squeezer with different bath states. Unitary
invariance and trace-norm contraction, with any reference,
give \cite{PLB}
\begin{equation}\label{eq:diamond}
\begin{aligned}
 \|\E^{\rm th}_{1/\tau,\nu_M}-\E^{\rm th}_{1/\tau,\nu}\|_\diamond
 &\le\|\theta_{\nu_M}-\theta_\nu\|_1\\
 &\le 2(\nu_M-\nu).
\end{aligned}
\end{equation}
For the second inequality, the photon probabilities at mean
$m$ are $r_m^j-r_m^{j+1}$ with $r_m=m/(m+1)$. Apply the
triangle inequality and sum the two geometric tails using
$\sum_{j\ge1}r_m^j=m$. This also covers the vacuum bath.

Replace the uses in an arbitrary adaptive $n$-use protocol
for $\E^{\rm th}_{1/\tau,\nu}$ one at a time. Later operations
contract trace distance, so the final trace-norm error is
at most $2n(\nu_M-\nu)$. Since $\mu-c=1/(\mu+c)$, taking
$M=n^2$ makes this error vanish for each fixed $\tau\ne1$.
For finite messages, truncate and round the Bell outcomes
on a finite grid for each block. The tail probability vanishes
as the cutoff grows, and the rounding error vanishes by strong
continuity of displacements and dominated convergence.

With two-way classical communication, quantum transmission
and entanglement distribution have the same capacity. Sending
halves of maximally entangled pairs achieves distribution,
and teleportation gives the converse conversion. We may
therefore work with entanglement distribution, for which
the direction of transmission is immaterial.

Take any reliable sequence of $n$-use protocols for
$\E^{\rm th}_{1/\tau,\nu}$ with target Schmidt rank $d_n$.
The simulation uses exactly $n$ instances of
$\E^{\rm th}_{\tau,\nu}$, one for each resource state.
With $M=n^2$ the additional trace-norm error is $O(1/n)$
for fixed $\tau\ne1$. Thus the simulated sequence has
vanishing error and the same rate $(\log_2 d_n)/n$ at
each block length. Taking the supremum over achievable
rates gives
\begin{equation}\label{eq:simulation}
 Q_2(\E^{\rm th}_{\tau,\nu})
 \ge Q_2(\E^{\rm th}_{1/\tau,\nu}).
\end{equation}
Interchanging $\tau$ and $1/\tau$ gives the reverse
inequality and proves Eq.~\eqref{eq:reciprocity}.
The resource energy per use grows with $n$, so the
argument establishes reciprocity only for the
unconstrained capacities.\hfill$\square$

\hd{Proof of Corollary~\ref{cor:reverse}.}
Put $s=1-\eta$ and $F_\nu(s)=s+(6\nu+2)s^2$.
Since $d=s$ for gain $1/\eta$, Corollary~\ref{cor:unconstrained}(b)
gives $Q(\mathcal A_{1/\eta,\nu})=-\log_2s-g(\nu)$
whenever $F_\nu(s)\le c_\nu$.

\hd{Strict inequality.}
Suppose $\nu>0$ and $F_\nu(s)<c_\nu$. In the exchanged
description~\eqref{eq:reverse}, $y\to\infty$,
$\tau'\to1/\eta$ and $v'\to s(1+\nu)/\eta$.
For large $N$ this is an amplifier with bath mean
$v'/(\tau'-1)-1\to\nu$. The explicit test
\eqref{eq:test} therefore gives
\begin{equation}\label{eq:swapped-limit}
 \lim_{N\to\infty} B_y(\tau',v')=F_\nu(s)/c_\nu<1.
\end{equation}
Equation~\eqref{eq:otherway} applies at every sufficiently
large finite $N$. By Eq.~\eqref{eq:occupationlimits},
$g(N)-g(u)\to-\log_2s$ and $w\to\nu$. Hence
$D_\leftarrow(\Omega_N)=J_{\rm rev}(N)\to R_{\rm rev}$.

\hd{Equality and vacuum limits.}
If $F_\nu(s)=c_\nu$ and $\nu>0$, any $\eta'>\eta$ below
unity satisfies the strict test. Write $\Omega_N(\eta)$ for
the probe at fixed bath mean $\nu$. The factorization
$\LL_{\eta,\nu}=\LL_{\eta/\eta',\nu}\circ\LL_{\eta',\nu}$
implements the extra loss locally at the receiver. Thus
$D_\leftarrow(\Omega_N(\eta))\le
D_\leftarrow(\Omega_N(\eta'))$ for each $N$. Taking the
upper limit in $N$ gives
\begin{equation}\label{eq:reverse-upper}
 \limsup_{N\to\infty}D_\leftarrow(\Omega_N(\eta))
 \le -\log_2(1-\eta')-g(\nu).
\end{equation}
Let $\eta'\downarrow\eta$. Reverse hashing gives the matching
lower limit since $J_{\rm rev}(N)\to R_{\rm rev}$. The
many-copy distillation limit is taken first throughout.
For $\nu=0$, reverse hashing tends to $-\log_2s$, which
also upper bounds the rate by the pure-loss two-way
capacity \cite{PLOB}. This proves Eq.~\eqref{eq:revlimit}.

\hd{Comparison of the thresholds.}
Since $1/x=s/\eta>s$, Eq.~\eqref{eq:thermaltest}
implies
\begin{equation}\label{eq:stronger-test}
 F_\nu(s)<1/x+(6\nu+4)/x^2\le c_\nu .
\end{equation}
Both test functions increase strictly with $s$. Solving
$F_\nu(s)=c_\nu$ gives the minimum transmissivity for
Corollary~\ref{cor:reverse},
\begin{equation}\label{eq:rev-threshold}
 \eta_{\rm rev}=1-\frac{2c_\nu}{1+\sqrt{1+4(6\nu+2)c_\nu}}
 <\eta_0 .
\end{equation}
Thus the reverse formula extends below the forward threshold.
For $\eta\ge\eta_0$, Corollary~\ref{cor:unconstrained}(a) further gives
$Q(\LL_{\eta,\nu})=R_{\rm rev}+\log_2\eta$.
\hfill$\square$

\section{Strict superadditivity with a pure-loss channel}\label{ap:super}
\hd{Proof of Corollary~\ref{cor:super}.}
For $0<\lambda\le1/2$, the complementary output of $\LL_\lambda$ has transmissivity
$1-\lambda$. A further attenuation of transmissivity $\lambda/(1-\lambda)$ simulates
the receiver output, up to a phase. Thus $\LL_\lambda$ is antidegradable,
and $Q(\LL_\lambda,N_2)=0$ at every budget $N_2$. The best separate allocation
uses all $N$ photons on $\E$ and attains $J(N)$ by Theorem~1.

\hd{The joint input.}
For $0<t<N$ put $s=N-t$ and $L_s=s(s+1)$. Draw a geometric
photon number $j$ with probability $p_j=s^j/(1+s)^{j+1}$. Use
a number state on the first mode and a coherent state of real
amplitude proportional to $j-s$ on the second,
\begin{equation}\label{eq:mod}
 \rho_t=\sum_{j\ge0}p_j\,\op j\otimes\op{\alpha_j},
 \quad \alpha_j=\sqrt{t/L_s}\,(j-s).
\end{equation}
The geometric law has mean $s$ and variance $L_s$. Thus
$\sum_jp_j|\alpha_j|^2=t$ and the separable input has exactly
the prescribed total mean $N$.

\lemma{Entropy gain from number modulation}{lem:mod}
Let $B_1,B_2$ and $E_1,E_2$ be the two receivers and the two
full environments for Eq.~\eqref{eq:mod}. Define
\begin{subequations}\label{eq:mod-parameters}
\begin{align}
 r_s&=\frac{s(1-\ell)}{1+s}, \label{eq:mod-r}\\
 P_s&=\frac{1}{1+\tau s+v}, \label{eq:mod-P}\\
 a_s&=\frac{\lambda r_s}{L_s(1-r_s)^2}. \label{eq:mod-a}
\end{align}
\end{subequations}
For fixed $N>0$ and $0<\lambda\le1/2$, as $t\downarrow0$,
\begin{subequations}\label{eq:modcost}
\begin{align}
 S(B_1 B_2)&\ge g(\tau s+v)+P_N a_N\,t\log_2(1/t)
                 -O(t), \label{eq:modcost-receiver}\\
 S(E_1 E_2)&\le S(\Omega_s)+O(t). \label{eq:modcost-environment}
\end{align}
\end{subequations}
In particular $P_N a_N>0$.

\hd{Proof at the receiver.}
The first channel maps each number state to a number-diagonal
state by phase covariance. Its average output is thermal. The
joint entropy is $g(\tau s+v)$ plus the conditional entropy of
the second mode averaged over the first photon count. Keeping
only the vacuum outcome lower bounds this extra entropy.

For input $j$, the probability of this outcome is
$(1-\ell)^j/G$. All photons must be lost, then the amplifier
must emit no photons. Summing gives the probability
$1/[G(1+s)(1-r_s)]=P_s$
and the conditional law $(1-r_s)r_s^j$. Denote the conditional
second state by $\zeta_t$. Two independent draws $j,k$ from
this law and the coherent-state overlap give
\begin{equation}\label{eq:purity}
\begin{aligned}
 \Tr\zeta_t^2
 &=\mathbb E\exp[-\lambda t(j-k)^2/L_s]\\
 &=1-2a_s t+O(t^2).
\end{aligned}
\end{equation}
Indeed $\mathbb E(j-k)^2=2r_s/(1-r_s)^2$, and the fourth
moment is bounded uniformly near $s=N$. For the largest
eigenvalue $m$ we have $\Tr\zeta_t^2\le m\le\sqrt{\Tr\zeta_t^2}$.
Thus $1-m\ge a_s t-O(t^2)$ and $1-m=O(t)$.
Grouping the other eigenvalues gives
\begin{equation}\label{eq:conditional-gain}
 S(\zeta_t)\ge h_2(1-m)\ge a_N t\log_2(1/t)-O(t).
\end{equation}
Here $a_s=a_N+O(t)$. Multiplying by $P_s=P_N+O(t)$ gives
the first bound. Positivity follows from $0<\ell<1$.

\hd{Proof for the environment.}
Purify the input with orthogonal reference labels $\ket j_R$.
Conditional on $j$, pure loss splits the auxiliary coherent
amplitude into $\sqrt\lambda\,\alpha_j$ and
$\sqrt{1-\lambda}\,\alpha_j$, up to a fixed phase. On $RB_2$
use a controlled displacement to return $B_2$ to vacuum. The
entropy of $E_1E_2$ is now the entropy of the remaining state
$\widetilde\Omega_s$ on $RB_1$. Its $(j,k)$ reference block
equals that of $\Omega_s$ times the overlap of the two auxiliary
environment states,
\begin{equation}\label{eq:environment-overlap}
 \exp[-\beta(j-k)^2],~~
 \beta=\frac{(1-\lambda)t}{2L_s}.
\end{equation}
Equivalently this is phase diffusion on $R$ with a real Gaussian
phase of variance $2\beta$. It leaves both occupations unchanged
and multiplies $\langle a_R a_{B_1}\rangle$ by $e^{-\beta}$.

Write $u_s,w_s$ and $r$ for the thermal occupations and squeezing
parameter in Appendix~\ref{ap:environment} evaluated at energy $s$.
Conjugating the two thermal logarithms by the squeezer gives
\begin{subequations}\label{eq:thermal-log}
\begin{gather}
 \begin{aligned}
   H_s=-\log_2\Omega_s
 &=h_0+h_R\NN_R+h_B\NN_{B_1}\\
   &\quad-h_c(a_R a_{B_1}+a_R^\dagger a_{B_1}^\dagger),
 \end{aligned} \label{eq:thermal-H}\\
 h_c=[g'(u_s)+g'(w_s)]\cosh r\sinh r . \label{eq:thermal-coupling}
\end{gather}
\end{subequations}
The coefficients are bounded near $N$ by Eq.~\eqref{eq:ident}.
Nonnegativity of $D(\widetilde\Omega_s\Vert\Omega_s)$ yields
\begin{equation}\label{eq:environment-cost}
\begin{aligned}
 S(\widetilde\Omega_s)-S(\Omega_s)
 &\le\Tr[(\widetilde\Omega_s-\Omega_s)H_s]\\
 &=2h_c\sqrt{\tau L_s}(1-e^{-\beta})=O(t).
\end{aligned}
\end{equation}
This proves the second bound.\hfill$\square$

\hd{Strict gain.}
Since $J(N-t)=J(N)+O(t)$, Lemma~\ref{lem:mod} implies
\begin{equation}\label{eq:gain}
\begin{aligned}
 &\Ic(\rho_t,\E\otimes\LL_\lambda)-J(N)\\
 &\quad\ge P_N a_N\,t\log_2(1/t)-O(t)>0
\end{aligned}
\end{equation}
for sufficiently small $t$. Coherent-information achievability
\cite{WQ} gives the strict inequality in Eq.~\eqref{eq:super}.

\hd{Upper bound on the gain.}
Take an $n$-pair code with finite reference $R$. Apply only
the auxiliary loss channels. Write the resulting state of
$R$, the primary inputs $A$ and the auxiliary outputs $B_2$
as a spectral ensemble $\{p_i,\ket{\phi_i}_{RAB_2}\}$. Let
$\rho_i$ be its input marginals on $A$. The isometry of
$\E^{\otimes n}$ leaves $RB_1B_2E_1$ pure in each branch.
Concavity of conditional entropy and subadditivity give
\begin{equation}\label{eq:joint-entropy-bound}
\begin{aligned}
 -S(R|B_1B_2)
 &\le\sum_i p_i[S(B_1B_2)_i-S(E_1)_i]\\
 &\le\sum_i p_i\Ic(\rho_i,\E^{\otimes n})+S(B_2).
\end{aligned}
\end{equation}
All entropies are finite by the energy bound and finite
reference dimension. For $nt$ mean auxiliary photons,
$\sum_i p_i T_{\rho_i}\le n(N-t)$. Averaging the affine bound
from Eqs.~\eqref{eq:relative} and~\eqref{eq:tangent} at $N$ therefore
bounds the sum by $n[J(N)-tJ'(N)]$, even if some branches
exceed the budget. The thermal
entropy bound gives $S(B_2)\le n g(\lambda t)$. Since
$J'(N)\ge0$ and $t\le N$, decoder data processing and the
continuity estimate in Eq.~\eqref{eq:codebound} give the upper bound
in Eq.~\eqref{eq:super}.\hfill$\square$

\section{Thermal optimality at higher noise}
\label{ap:extension}

Zhuang~\cite{Zhuang} enlarged the region of thermal optimality
for thermal loss. Combining his receiver inequalities with
Lemma~\ref{lem:env} extends the improvement to noisy amplification and
additive Gaussian noise.

\hd{Finite energy.}
For $N,v,\delta>0$, let $\varphi=(1+\sqrt{5})/2$ and
$R=(v+\varphi\delta)/\tau$.
Theorem~1 holds under the weaker condition
\begin{equation}\label{eq:ext-criterion}
 B_N^{(\varphi)}(\tau,v):=
 \frac{z_N^2}{\tau}\left(1+2R+\frac{R^2}{N+1}\right)\leq 1.
\end{equation}
Equivalently, replace $A$ in Eq.~\eqref{eq:test} by
$A_\varphi=\tau+v+\varphi\delta=A-(2-\varphi)\delta$.
Thus $Q(\E_{\tau,v},N)=J(N)$, and the thermal product
maximizes coherent information at every block length.
The maximizer is unique if the inequality is strict.

\hd{Proof.}
Since $v<z_N^2\leq\tau$, we may amplify
first and attenuate last. With $a=\tau-v=1-\delta\in(0,1)$
and $G'=\tau/a>1$,
\begin{equation}\label{eq:ext-cascade}
 \E_{\tau,v}=\LL_a\circ\mathcal A_{G'}.
\end{equation}
Since $aG'=\tau$ and $a(G'-1)=v$, the receiver annihilator
agrees with that of Eq.~\eqref{eq:cascade} up to vacuum phases. The relative unitary
commutes with all receiver Weyl operators and thus acts only
on the environment. Conjugating both arguments by this
unitary preserves $\qf$.

In the notation of Appendix~\ref{ap:environment}, put
\begin{equation}\label{eq:ext-meas}
 \mathcal M_h^x(T)=
 \big\|P_{\sqrt{(x+1)/(x+h)}}p_{T,x+1}\big\|_2^2,\qquad h\geq1.
\end{equation}
By Gaussian conditioning this is the squared likelihood
norm for heterodyne detection followed by Gaussian noise
of variance $h-1$.
For the correlation $b$ of Lemma~\ref{lem:env}, Eq.~\eqref{eq:correlation-b} gives
\begin{equation}\label{eq:ext-noise}
 h_*=\frac{N+1}{b^2}-N
 =\sqrt{(N+1)(N+\tau/z_N^2)}-N .
\end{equation}
Squaring shows that Eq.~\eqref{eq:ext-criterion} is equivalent
to $h_*\geq H:=1+R$, so $b<1$. The key observation is that
$H'=2+G'(H-2)$ satisfies
\begin{equation}\label{eq:ext-match}
 a(H'-1)=\tau(H-1)-v=\varphi(1-a).
\end{equation}
This is precisely Zhuang's beam-splitter threshold. His
amplifier interpolation also applies since $2+e^t(H-2)>1$
for $0\leq t\leq\ln G'$.

Write $V_n=(W\otimes\I_F)U$ for the block isometry, where
$U$ amplifies into $YF$ and $W$ splits $Y$ into $BC$.
Thus $E=CF$. For $\Omega\geq0$ on the joint output with
finite photon support and trace at most one, set
$T=V_n^\dagger\Omega V_n$.
The splitter preserves total photon number and the amplifier
preserves the number difference, so $T$ has finite support.
Put $m=G'(N+1)-1$, so $am=y$. Apply Eq.~(F.12) of
Ref.~\cite{Zhuang} to $(W^\dagger\otimes\I_F)\Omega(W\otimes\I_F)$
and then Eq.~(F.10) there to $\Omega_{BC}$. This gives
\begin{equation}\label{eq:ext-receiver}
 \begin{aligned}
 \mathcal M_H^N(T)
 &\leq\mathcal M_{H'}^m(W^\dagger\Omega_{BC}W)\\
 &\leq\qf(\Omega_B\Vert\sigma_B^{\otimes n}).
 \end{aligned}
\end{equation}

Let $\alpha=(N+H)/(N+h_*)$ and $\lambda=2\alpha/(1+\alpha)$.
Passing from $H$ to $h_*$ applies $P_{\sqrt\alpha}$ to
the likelihood. Gaussian hypercontractivity bounds its
$L^2$ norm after smoothing by its initial $L^{1+\alpha}$
norm. Interpolating between $L^1$ and $L^2$ and using
$\Tr T\leq1$, we obtain from Lemma~\ref{lem:env}
\begin{equation}\label{eq:ext-environment}
 \begin{aligned}
 \qf(\Ec^{\otimes n}(T)
       \Vert\sigma_E^{\otimes n})
 &=\mathcal M_{h_*}^N(T)\\
 &\leq[\mathcal M_H^N(T)]^\lambda .
 \end{aligned}
\end{equation}
Combining Eqs.~\eqref{eq:ext-receiver} and~\eqref{eq:ext-environment}
and removing the cutoffs as in Sec.~\ref{sec:transfer-gaussian}
gives Eq.~(F.3) of Ref.~\cite{Zhuang} with exponent $\lambda$
for all subnormalized $\Omega\geq0$.
The entropy comparison in Appendix~F.7 of that work then gives
$D_E\leq\lambda D_B$ for every finite-energy input $\rho$,
where $D_X=D(\rho_X\Vert\sigma_X^{\otimes n})$.
The required cross entropies are finite because the
reference logarithms are quadratic. By Lemma~\ref{lem:tangent},
\begin{equation}\label{eq:ext-affine}
 \begin{aligned}
 \Ic(\rho,\E^{\otimes n})
 &\leq nJ(N)+J'(N)(T_\rho-nN)\\
 &\quad -(1-\lambda)D_B .
 \end{aligned}
\end{equation}
As in Appendix~\ref{ap:condition}, number states of arbitrarily high energy
give $J'(N)\geq0$. For $T_\rho\leq nN$ the bound is thus
at most $nJ(N)$, attained by $\theta_N^{\otimes n}$. The
coding argument of Appendix~\ref{ap:condition} gives the capacity.
If $B_N^{(\varphi)}<1$, then $\lambda<1$ and equality
forces $D_B=0$. This fixes the input uniquely since
$\tau>0$ and the Gaussian multiplier of the channel
never vanishes.\hfill$\square$

\begin{figure*}[t!]
\centering
\includegraphics[width=0.9\textwidth]{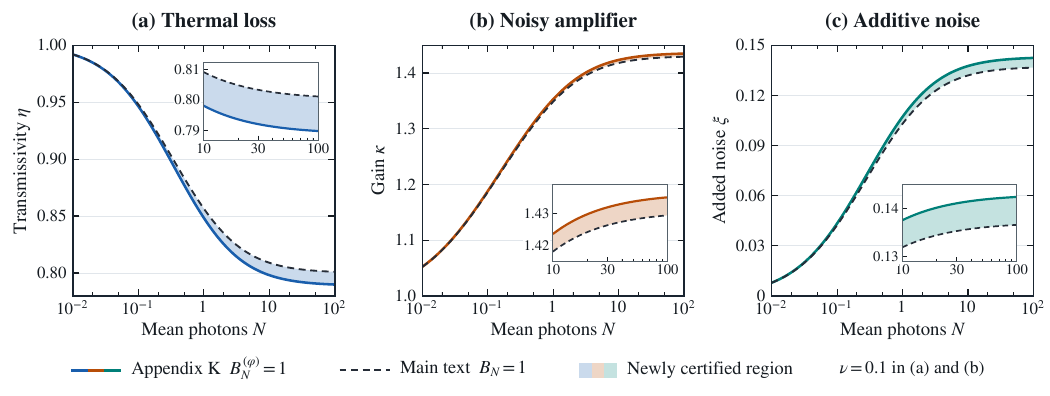}
\caption{Regions of thermal optimality for (a) thermal loss,
(b) noisy amplification, and (c) additive Gaussian noise.
Solid curves show the improved boundaries $B_N^{(\varphi)}=1$
from Eq.~\eqref{eq:ext-criterion}, and dashed curves show the
original boundaries $B_N=1$ from Eq.~\eqref{eq:test}.
The shaded bands mark the additional regions
$B_N^{(\varphi)}\leq 1<B_N$.
The bath occupation is $\nu=0.1$ in (a) and (b).
The insets magnify the range $10\leq N\leq100$ photons per use.}
\label{fig:ext-regions}
\end{figure*}

\hd{Consequences.}
In Eq.~\eqref{eq:cubic}, set $d_0=R/t$. Using
$1+\varphi=\varphi^2$, we replace the coefficients in
Eq.~\eqref{eq:boundary-parameters} by
\begin{equation}\label{eq:ext-coefficients}
 d_0=\begin{cases}
 \varphi+\varphi^2\nu & \text{thermal loss},\\
 1+\varphi^2\nu & \text{noisy amplification},\\
 \varphi^2 & \text{additive noise}.
 \end{cases}
\end{equation}
Since the cubic increases with $d_0$, the smaller coefficients
enlarge all three regions at every $N>0$. The first case
recovers Theorem~2 of Ref.~\cite{Zhuang}. At fixed $N$, the improved criterion certifies thermal
optimality at lower transmissivities, higher amplifier gains,
and larger additive noise levels, as we can see in Fig.~\ref{fig:ext-regions}.

Let $d=1-1/\kappa$ and $F_\varphi(d)=d+2(1+\varphi^2\nu)d^2$.
Taking $N\to\infty$ in Eq.~\eqref{eq:ext-criterion} enlarges
the domains in Corollary~\ref{cor:unconstrained}(b,c), giving
\begin{align}
 Q(\mathcal A_{\kappa,\nu})&=-\log_2 d-g(\nu),
 & F_\varphi(d)&\leq c_\nu,\label{eq:ext-amp}\\
 Q(\mathcal Z_\xi)&=-\log_2(e\xi),
 & 0<\xi&\leq\xi_\varphi,\label{eq:ext-add}
\end{align}
where $\xi_\varphi=[2(1+\sqrt{1+2\varphi^2})]^{-1}
\simeq0.143$ replaces $(\sqrt7-1)/12\simeq0.137$.
If the limiting test is strict, Eq.~\eqref{eq:ext-criterion}
holds for all sufficiently large $N$. At equality, output
processing from smaller gains or noise levels gives the
upper bound as in Appendix~\ref{ap:energy}. Thermal inputs attain it
in the limit.

For thermal loss set $s=1-\eta$. In the exchanged
description~\eqref{eq:reverse}, $B_y^{(\varphi)}(\tau',v')$
tends to $F_\varphi(s)/c_\nu$ by the argument of
Appendix~\ref{ap:oneway}. Corollary~\ref{cor:reverse}
therefore extends to $F_\varphi(s)\leq c_\nu$, giving
\begin{equation}\label{eq:ext-reverse}
 \lim_{N\to\infty}D_{\leftarrow}(\Omega_N)
 =Q(\mathcal A_{1/\eta,\nu})=-\log_2s-g(\nu).
\end{equation}
Under strict inequality, averaging Eq.~\eqref{eq:ext-affine}
over the instrument on the exchanged probe cancels the
energy correction. Reverse hashing then attains the bound
for all sufficiently large $N$.
At equality, local attenuation from $\eta'>\eta$ bounds the
rate from above. Take the upper limit in $N$, then let
$\eta'\downarrow\eta$. Reverse hashing gives the matching
lower bound.
\par


\begin{thebibliography}{99}

% \fontsize{7}{9.65}\selectfont
% \interlinepenalty=10000
% \rightskip=0pt plus 1em\relax

\bibitem{Lloyd} S.~Lloyd, Capacity of the noisy quantum channel,
Phys. Rev. A \href{https://arxiv.org/abs/quant-ph/9604015}{\textbf{55}, 1613 (1997)}.

\bibitem{Devetak} I.~Devetak, The private classical capacity and
quantum capacity of a quantum channel, IEEE Trans. Inf. Theory
\href{https://arxiv.org/abs/quant-ph/0304127}{\textbf{51}, 44 (2005)}.

\bibitem{WQ} M.~M.~Wilde and H.~Qi, Energy-constrained private and
quantum capacities of quantum channels, IEEE Trans. Inf. Theory
\href{https://arxiv.org/abs/1609.01997}{\textbf{64}, 7802 (2018)}.

\bibitem{HW} A.~S.~Holevo and R.~F.~Werner,
Evaluating capacities of bosonic Gaussian channels,
Phys. Rev. A \href{https://arxiv.org/abs/quant-ph/9912067}{\textbf{63}, 032312 (2001)}.

\bibitem{WPG} M.~M.~Wolf, D.~P\'erez-Garc\'ia, and G.~Giedke,
Quantum capacities of bosonic channels,
Phys. Rev. Lett. \href{https://arxiv.org/abs/quant-ph/0606132}{\textbf{98}, 130501 (2007)}.

\bibitem{SWAT} K.~Sharma, M.~M.~Wilde, S.~Adhikari, and M.~Takeoka,
Bounding the energy-constrained quantum and private capacities of
phase-insensitive bosonic Gaussian channels, New J. Phys. \href{https://arxiv.org/abs/1708.07257}{\textbf{20},
063025 (2018)}.

\bibitem{NAJ} K.~Noh, V.~V.~Albert, and L.~Jiang,
Improved quantum capacity bounds of Gaussian loss channels and
achievable rates with Gottesman--Kitaev--Preskill codes,
IEEE Trans. Inf. Theory \href{https://arxiv.org/abs/1801.07271}{\textbf{65}, 2563 (2019)}.

\bibitem{Lin} M.~Lin, Tighter bounds on the quantum capacity of the
additive Gaussian noise channel, \arx{2612.04887} (2026).

\bibitem{NPJ} K.~Noh, S.~Pirandola, and L.~Jiang,
Enhanced energy-constrained quantum communication over bosonic
Gaussian channels, Nat. Commun. \href{https://arxiv.org/abs/1811.06988}{\textbf{11}, 457 (2020)}.

\bibitem{NC} M.~A.~Nielsen and I.~L.~Chuang,
\href{https://doi.org/10.1017/CBO9780511976667}{\emph{Quantum Computation and Quantum Information}},
10th anniversary ed. (Cambridge University Press, Cambridge, 2010).

\bibitem{Simeone} O.~Simeone,
\href{https://doi.org/10.1017/9781009579551}{\emph{Classical and Quantum Information Theory:
Uncertainty, Information, and Correlation}}
(Cambridge University Press, Cambridge, 2026).

\bibitem{SSY} G.~Smith, J.~A.~Smolin, and J.~Yard,
Quantum communication with Gaussian channels of zero quantum
capacity, Nat. Photonics \href{https://arxiv.org/abs/1102.4580}{\textbf{5}, 624 (2011)}.

\bibitem{LTAL} Y.~Lim, R.~Takagi, G.~Adesso, and S.~Lee,
Activation and superactivation of single-mode Gaussian quantum
channels, Phys. Rev. A \href{https://arxiv.org/abs/1901.03147}{\textbf{99}, 032337 (2019)}.

\bibitem{Holevo} A.~S.~Holevo, Single-mode quantum Gaussian channels:
Structure and quantum capacity, Probl. Inf. Transm. \href{https://arxiv.org/abs/quant-ph/0607051}{\textbf{43}, 1
(2007)}.

\bibitem{SP} S.~Pirandola, Energy-constrained two-way capacity bounds for
noisy Gaussian channels, \arx{2610.08786} (2026).

\bibitem{DW} I.~Devetak and A.~Winter, Distillation of secret key and
entanglement from quantum states, Proc. R. Soc. A \href{https://arxiv.org/abs/quant-ph/0306078}{\textbf{461}, 207
(2005)}.

\bibitem{RCI} R.~Garc\'ia-Patr\'on, S.~Pirandola, S.~Lloyd, and J.~H.~Shapiro,
Reverse coherent information, Phys. Rev. Lett. \href{https://arxiv.org/abs/0808.0210}{\textbf{102}, 210501
(2009)}.

\bibitem{PGPBL} S.~Pirandola, R.~Garc\'{i}a-Patr\'{o}n, S.~L.~Braunstein, and S.~Lloyd,
Direct and reverse secret-key capacities of a quantum channel,
Phys. Rev. Lett. \href{https://doi.org/10.1103/PhysRevLett.102.050503}{\textbf{102}, 050503 (2009)}.

\bibitem{PLOB} S.~Pirandola, R.~Laurenza, C.~Ottaviani, and L.~Banchi,
Fundamental limits of repeaterless quantum communications,
Nat. Commun. \href{https://arxiv.org/abs/1510.08863}{\textbf{8}, 15043 (2017)}.

\bibitem{BK} S.~L.~Braunstein and H.~J.~Kimble, Teleportation of
continuous quantum variables, Phys. Rev. Lett.
\href{https://doi.org/10.1103/PhysRevLett.80.869}{\textbf{80}, 869 (1998)}.

\bibitem{LLSBP} R.~Laurenza, C.~Lupo, G.~Spedalieri, S.~L.~Braunstein,
and S.~Pirandola, Channel simulation in quantum metrology,
Quantum Meas. Quantum Metrol. \href{https://doi.org/10.1515/qmetro-2018-0001}{\textbf{5}, 1 (2018)}.

\bibitem{PLB} S.~Pirandola, R.~Laurenza, and S.~L.~Braunstein,
Teleportation simulation of bosonic Gaussian channels: Strong and
uniform convergence, Eur. Phys. J. D
\href{https://arxiv.org/abs/1712.01615}{\textbf{72}, 162 (2018)}.

\bibitem{pure} S.~Pirandola, Energy-constrained two-way capacities of
pure-loss and quantum-limited amplifier channels, \arx{2610.06832} (2026).

\bibitem{BP} M.~Barber and S.~Pirandola, Improved lower bound for the
two-way-assisted quantum capacity of the bosonic thermal-loss channel,
\arx{2609.27792} (2026).

\bibitem{PPT} M.~Barber and S.~Pirandola, PPT-assisted capacities of
bosonic Gaussian channels, \arx{2610.26783} (2026).

\bibitem{Winter} A.~Winter, Tight uniform continuity bounds for quantum
entropies: conditional entropy, relative entropy distance and energy
constraints, Commun. Math. Phys. \href{https://arxiv.org/abs/1507.07775}{\textbf{347}, 291 (2016)}.

\bibitem{MaoFang}
H.~Mao and K.~Fang,
The quantum capacity of depolarizing channels:
an exact solution in the low-noise regime,
\arx{2612.20522} (2026).

\bibitem{Bhalerao}
S.~Bhalerao, L.~Lami, F.~Leditzky, D.~Leung,
F.~A.~Mele, G.~Smith, and M.~Tomamichel,
Single-letter quantum capacity of low-noise channels,
\arx{2612.22841} (2026).

\bibitem{Mele}
F.~A.~Mele, G. Catalano, M. Fanizza, V. Giovannetti, and L. Lami,
Bosonic quantum communication beyond the thermal threshold,
\arx{2607.27449v3} (2026). Version 3.

\bibitem{Zhuang}
Q.~Zhuang,
Near-optimality and exact optimality of thermal encoding
over bosonic thermal-loss channels,
\arx{2612.27473} (2026).

\end{thebibliography}
\end{document}